\documentclass{article}

\usepackage{graphicx}
\usepackage{physics}
\usepackage{amsmath}
\usepackage{amsfonts}
\usepackage{epstopdf}
\usepackage{amssymb}
\usepackage{float}
\usepackage{cite}
\usepackage{xcolor}
\usepackage[noblocks]{authblk}
\usepackage[labelfont=bf,labelsep=none]{caption}
\usepackage{booktabs}
\usepackage{array}
\usepackage{hyperref}
\usepackage{microtype}
\title{Information Backflow and Charging Performance of a Two-Atom Quantum Battery in a Zero-Index Metamaterial}

\author[]{Meysam Helmi Barati Farimani and Ali Mortezapour \footnote{mortezapour@guilan.ac.ir}}
\affil[]{\small Department of Physics, University of Guilan, P. O. Box 41335--1914, Rasht, Iran}

\date{}

\begin{document}
	\maketitle
	\begin{abstract} 
		We investigate the non-Markovian dynamics and charging performance of a two-atom quantum battery embedded in a zero-index metamaterial. The dynamics are governed by symmetric and antisymmetric collective modes coupled to a structured reservoir. We quantify information backflow using the Breuer–Laine–Piilo measure and optimize the initial-state pair within the single-excitation subspace. An analytical reduction of the trace distance enables this optimization via a one-dimensional search. We compare the optimized measure with that of the symmetric–antisymmetric state pair and examine the information backflow accessible to the battery. We then study the effects of interatomic interaction, surface-plasmon coupling strength, and detuning on stored energy, average charging power, and ergotropy. The results show that persistent energy oscillations do not necessarily enhance extractable work. Moreover, the relationship between maximum ergotropy and accumulated battery-accessible information backflow depends on the system parameters, demonstrating that information backflow alone is not a universal indicator of improved battery performance.
	\end{abstract}

	\section{Introduction}
	Advances in the preparation, control, and measurement of quantum states have opened new possibilities for information processing, communication, and sensing~\cite{Dowling2003Technology,Acin2018Roadmap, Clark2026, Alexander2025, Main2025}. These developments also motivate the study of energy storage and delivery at the quantum scale. A quantum battery (QB) is a physical system that stores energy in quantum degrees of freedom during charging and makes that energy available for subsequent use~\cite{Alicki2013Work,Binder2015Quantacell,Andolina2019ManyBody,Downing2023Quadratic,Hadipour2023Moving,Quach2023Future,Guo2024Rosen,Song2024Remote,Campaioli2024Batteries,Camposeo2025Materials,Ferraro2026Opportunities, hadipour2025amplified, Helmi2026Detuning}. One proposed role for a QB is to supply energy locally for operations on quantum bits~\cite{Chiribella2021Gates,Kurman2026Computation}. For such a task, the increase in the battery's mean energy during charging and the work available from the charged state answer different questions. The maximum work extractable from a quantum battery through cyclic unitary operations is quantified by its ergotropy, which depends on both the battery state and its Hamiltonian~\cite{Allahverdyan2004Ergotropy,Alicki2013Work,Campaioli2024Batteries}.
	
	The charging mechanism depends on the physical degrees of freedom that act as the charger and mediate energy transfer to the battery. In a Tavis--Cummings QB, an initially populated field mode can charge an ensemble of two-level atoms through their collective coupling to that mode~\cite{Tavis1968,Yang2024Tavis}. A common electromagnetic field can also mediate energy exchange when the excitation is initially carried by a separate two-level charger. This possibility has been studied for atoms coupled to a dissipative cavity and for charger–battery systems mediated by waveguides, including architectures based on topological photonic environments~\cite{Hadipour2023Moving,Song2024Remote, Lu2025} In a dissipative array of coupled cavities, Cong \textit{et al.} showed that detuning an intermediate cavity can switch energy transfer between a charger and a battery at opposite ends of the array~\cite{Cong2026Switch}. Experiments with organic microcavities have also demonstrated a complementary charging mechanism, in which the collective absorption of an optical pulse produces an electrical output when charge-transport layers are incorporated into the device~\cite{Quach2022Absorption,Hymas2026Power}.
	
	When the field participates in excitation transfer, its influence on the atoms can persist over a significant part of the charging interval. One way to probe this memory is to follow the distinguishability of two initial atomic states.For CP-divisible dynamics, the trace distance between any two evolving quantum states is nonincreasing. A temporary increase in the trace distance therefore signals a breakdown of CP divisibility and constitutes information backflow according to the Breuer–Laine–Piilo (BLP) approach~\cite{Breuer2009BLP,Breuer2016Memory}. The total amount of information backflow depends on the chosen pair of initial states, which motivates the optimization over initial-state pairs in the BLP measure~\cite{Breuer2009BLP,Wissmann2012Pairs}. A measure evaluated for a prescribed pair instead quantifies the recovery of distinguishability for those particular preparations and need not coincide with the optimized BLP measure.
	
	Recent developments have emphasized that an increase in the trace distance between two evolving states, although commonly interpreted as information backflow, does not necessarily establish an actual transfer of information from the environment to the system. In particular, information revivals may, under certain conditions, admit a noncausal explanation involving environmental degrees of freedom that have never interacted with the system \cite{Buscemi2025}. This distinction motivates a more careful interpretation of trace-distance-based measures of non-Markovianity. A complementary perspective concerns the quantum contribution to non-Markovianity in tripartite states, for which squashed quantum non-Markovianity provides a measure based on quantum conditional mutual information \cite{Gangwar2025}. These developments provide a useful framework for distinguishing the recovery of state distinguishability from genuine information backflow and from non-Markovian correlations of genuine quantum origin.
	
	Previous studies of open quantum batteries have shown that the influence of environmental memory on battery performance depends on the physical model and the performance measure considered. Models with a structured reservoir or a dephasing charger have identified regimes in which memory favors the recovery of ergotropy or raises its peak above the corresponding Markovian prediction~\cite{Li2022Reservoirs,Wang2026Memory}. Hadipour \textit{et al.} found that the structured reservoir in their atom--cavity model permitted greater energy storage and work extraction than its memoryless counterpart~\cite{Hadipour2024Cavity}. Li \textit{et al.} showed that the peak charging power, stored energy, and extractable work could be increased by tuning the charger--battery coupling relative to the charger--bath coupling~\cite{Li2025Bath}. More recently, Zhao showed that transient energy backflow induced by an auxiliary oscillator can enhance the ergotropy of an open qubit quantum battery~\cite{Zhao2026}. These comparisons concern the energy delivered to the battery and the fraction available for work. Related studies have examined how spectral detuning and interactions shape energetic channels in finite many-body quantum batteries and govern ergotropy transport in spin chains \cite{Murphy2026, Murphy2025}.A related but distinct question concerns the extent to which information about the initial preparation becomes accessible again during the evolution. Morrone \textit{et al.} used a geometric measure to examine memory in both the joint charger--battery system and the battery alone. In their collision model, the maximum steady-state ergotropy occurred at parameters for which the battery's geometric measure vanished~\cite{Morrone2023Collisions}. Our earlier study considered coherent exchange between two qubits coupled to their own structured reservoirs and examined how detuning affects the onset of extractable work~\cite{Helmi2026Detuning}.
	
	When a common field mediates charging, the positions at which the charger and battery couple to that field also enter the dynamics. Qiao and Zhao considered two giant atoms coupled to a waveguide at multiple, spatially separated points. In their braided configuration, photons propagating between coupling points mediate non-Markovian interactions~\cite{Qiao2026Giant}. More closely related to our setting, Hadipour and Haseli studied two qubits in a structured waveguide and showed that the phase set by their separation modifies collective decay and can enhance revivals of ergotropy~\cite{Hadipour2026Spatial}. These studies motivate a question about the relation between collective dynamics and locally extractable work. When the battery recovers information about which atom was initially excited, do the parameters that favor this recovery also favor work extraction during the same charging interval?
	
	We examine this question at the interface of two metamaterial slabs. At a metal–dielectric interface, coupling between collective charge-density oscillations and the electromagnetic field gives rise to surface-plasmon polaritons, whose fields are localized near the interface~\cite{Barnes2003Plasmons,Tame2013Plasmonics}. In the structure considered here, a slab of negative permittivity is paired with a slab of negative permeability. For equal thicknesses and ideally complementary material parameters, the effective permittivity and permeability of the pair vanish at the design frequency, while the interface supports a resonant surface field~\cite{Jiang2007Zero,Fang2017Slabs}. The two atoms couple to the surface-plasmon field through collective symmetric and antisymmetric channels. An excitation initially localized on one atom is a superposition of these two collective states, and the difference between their coupling strengths governs the subsequent excitation transfer between the atoms~\cite{Ficek2002Collective,Fang2017Slabs}. Although the collective coupling resembles that in the Tavis–Cummings model, the excitation is initially supplied by one of the atoms in the present system, while the mediating electromagnetic field constitutes a structured continuum rather than a single discrete mode~\cite{Tavis1968,Fang2017Slabs}.
	
	We first derive an analytical expression for the trace distance between orthogonal pure-state pairs in the single-excitation subspace. This expression depends on a single parameter $x$, reducing the optimization of the BLP measure to a one-dimensional numerical search. We then compare the optimized measure with that obtained from the symmetric–antisymmetric collective-state pair. To examine information backflow at the battery level, we consider two global preparations in which the initial excitation is localized on either the charger or the battery. A genuine BLP comparison for the battery alone would require varying its initial state while keeping the charger and field preparations fixed, so that the same reduced dynamics is considered for both initial states~\cite{Laine2010Witness,Breuer2016Memory}. In the present case, however, the atomic initial states differ between the two preparations. The trace distance between the corresponding reduced battery states therefore quantifies how well measurements on the battery distinguish these specific global preparations and characterizes pair-specific battery-accessible information backflow, rather than an independently optimized BLP measure of the reduced battery dynamics.
	
	Section~\ref{sec2} introduces the physical model and the collective atomic dynamics. Section~\ref{sec3} examines information backflow for the joint system and for the selected reduced battery states. Section~\ref{sec4} analyzes the stored energy, average charging power, and ergotropy as functions of the interatomic interaction, the atom--surface-plasmon coupling strength, and the detuning. Section~\ref{sec5} summarizes the conclusions.
	\section{Physical Model and Dynamical Evolution}\label{sec2}
	\begin{figure}[H]
		\centering
		\includegraphics[width= 1\linewidth]{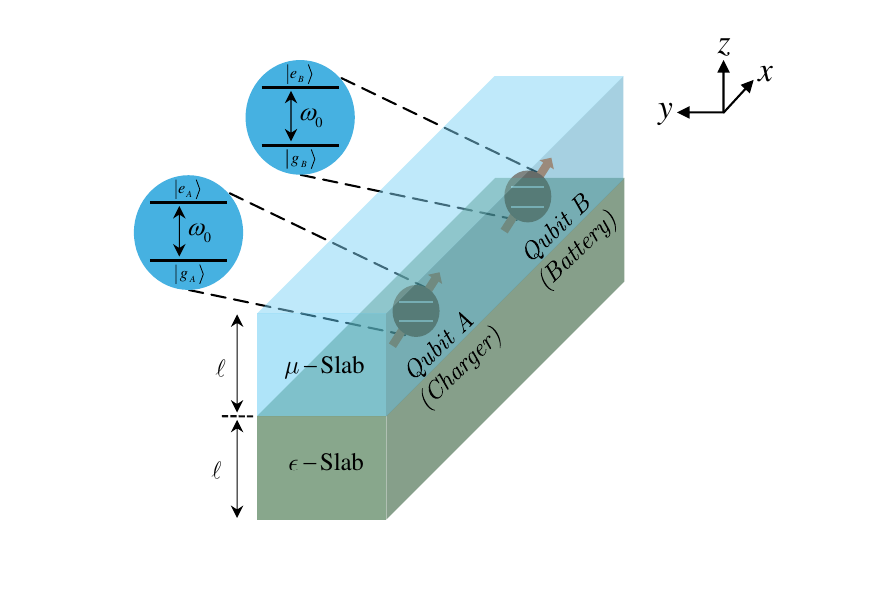}
		\caption{Schematic illustration of two identical two-level atoms positioned in the $\mu$-negative slab at a distance $z_0$ from the interface with the $\epsilon$-negative slab. The two slabs have equal thicknesses and form the zero-index metamaterial structure. Atoms $A$ and $B$ act as the charger and battery, respectively.}
		\label{fig1}
	\end{figure}
	
	We consider two identical two-level atoms, denoted by $A$ and $B$, positioned near the interface between two metamaterial slabs: a $\mu$-negative slab and an $\epsilon$-negative slab. The two slabs are assumed to have equal thicknesses and complementary electromagnetic responses, such that the paired structure supports a zero effective refractive index at the operating frequency. This configuration produces a strongly modified electromagnetic environment near the interface, which supports the surface-plasmon-mediated interaction between the atoms. This configuration corresponds to a zero-index metamaterial with a large electromagnetic mode density near the interface. The two atoms are placed in the $\mu$-negative slab at a distance $z_0$ from the interface. 
	
	The geometry is illustrated schematically in Fig.~\ref{fig1}. Both atoms have the same transition frequency $\omega_0$, with ground and excited states denoted by $|g_j\rangle$ and $|e_j\rangle$, respectively, where $j=A,B$. In the quantum-battery configuration considered here, atom $A$ acts as the charger, whereas atom $B$ constitutes the battery. The two atoms interact with the electromagnetic field through electric-dipole coupling. The surface-plasmon field supported by the metamaterial interface provides a common electromagnetic environment through which excitation can be transferred from the charger to the battery. 
	
	The total Hamiltonian is written as \cite{Buhmann2007Dispersion}
	\begin{equation} 
		\label{eq1}
		\hat{\mathcal{H}} = \hat{\mathcal{H}}_0 + \hat{\mathcal{H}}_I,
	\end{equation}
	where
	\begin{equation} 
		\label{eq2}
		\begin{split}
			\hat{\mathcal{H}}_0 &= \frac12 \sum_{j = A,B} \hbar \omega_0 \hat{\sigma}_{zj} + \hbar \sum_{\zeta = e,m} \int \dd{\mathbf{r}} \int_{0}^{\infty} \dd{\omega} \, \omega \, \hat{\mathbf{A}}^\dagger_\zeta(\mathbf{r},\omega) \hat{\mathbf{A}}_\zeta(\mathbf{r},\omega),\\
			\hat{\mathcal{H}}_I &= - \sum_{j = A,B} \left[\mathbf{p}_j \cdot \int_{0}^{\infty} \dd{\omega} \, \hat{\mathbf{E}}^{(+)}(\mathbf{r}_j,\omega) \, \hat{\sigma}^+_j + \text{H.c.} \right].
		\end{split}
	\end{equation}
	Here, $\hat{\mathbf P}_j$ denotes the electric-dipole operator of atom $j$, and the interaction Hamiltonian is written within the electric-dipole and rotating-wave approximations. The common field couples the two atoms through their interaction with the electromagnetic modes supported by the metamaterial structure. $\hat{\mathbf{A}}^\dagger_\zeta(\mathbf{r},\omega)$ and $\hat{\mathbf{A}}_\zeta(\mathbf{r},\omega)$ are the creation and annihilation operators of the medium-assisted electromagnetic excitations, $\hat{\sigma}^+_j$ is the raising operator of atom $j$, and $\zeta = e,m$ denotes the noise polarization associated with the $\epsilon$-negative material and the noise magnetization associated with the $\mu$-negative material, respectively. The positive-frequency electric-field operator is determined by the Green tensor of the structure and therefore incorporates the electromagnetic mode density experienced by the atoms. 
	The frequency-dependent material parameters are modeled as \cite{Jiang2007Zero,Shelby2001Microwave}
	\begin{align}
		\frac{\mu_1(\omega)}{\mu_0} &= 1 + \frac{\omega^2_{mp}}{\omega^2_{mo} - \omega^2 - i\omega\eta_m},\label{eq3}\\
		\frac{\epsilon_2(\omega)}{\epsilon_0} &= 1 + \frac{\omega^2_{ep}}{\omega^2_{eo} - \omega^2 - i\omega\eta_e},\label{eq4}
	\end{align}
	Here, $\omega_{mp}$ and $\omega_{ep}$ denote the magnetic and electric plasmon frequencies, respectively, while $\omega_{m0}$ and $\omega_{e0}$ are the corresponding material resonance frequencies. The subscripts $m$ and $e$ refer to the magnetic response of the $\mu$-negative slab and the electric response of the $\varepsilon$-negative slab, respectively. The parameters $\eta_m$ and $\eta_e$ characterize the Ohmic losses associated with these two material responses. 
	\subsection{Single-excitation Dynamics}\label{sec2.1}
	Within the rotating-wave approximation, the total number of excitations is conserved. We therefore consider the charging dynamics in the single-excitation sector, with the charger initially excited, the battery in its ground state, and the electromagnetic environment in its vacuum state. The initial state is consequently given by
	\begin{equation}
		\label{eq5}
		\ket{\Psi\left(0\right)} = \ket{e_A, g_B}\ket{\left\{0\right\}}.
	\end{equation}
	The state at a later time can be written as
	\begin{align}
		\ket{\Psi(t)} & = C_1(t) e^{-i\omega_0 t} \ket{\left\{0\right\}}\ket{e_A,g_B} + C_2(t) e^{-i\omega_0 t} \ket{\left\{0\right\}}\ket{g_A,e_B}\notag\\
		&+ \sum_{\zeta = e,m} \int_{0}^{\infty} \dd{\omega} e^{-i\omega_0 t} \int \dd{\mathbf{r}} \, C_\zeta(\mathbf{r},\omega,t) \cdot \ket{1_\zeta(\mathbf{r},\omega)}\ket{g_A,g_B}.\label{eq6}
	\end{align} 
	The amplitudes $C_1(t)$ and $C_2(t)$ describe the probability amplitudes for the excitation to reside in the charger and battery, respectively, whereas the last term accounts for excitation transferred to the electromagnetic environment. Thus, the evolution of $C_1(t)$ and $C_2(t)$ determines the charging dynamics of the two-atom system. 
	\subsection{Collective Symmetric and Antisymmetric Modes}\label{sec2.2}
	The dynamics becomes particularly transparent in the collective basis,
	\begin{equation}
		\label{eq7}
		\begin{split}
			C_s = \frac{C_1 + C_2}{\sqrt{2}}\\
			C_a = \frac{C_1 - C_2}{\sqrt{2}}
		\end{split}
	\end{equation}
	Here, $|s\rangle$ and $|a\rangle$ denote the symmetric and antisymmetric collective states, respectively. In this basis, the dynamics separate into two independent collective channels, characterized by the amplitudes $C_s(t)$ and $C_a(t)$. The structured electromagnetic environment couples these channels to the surface-plasmon field with different strengths, allowing their relative contributions to be controlled through the interatomic separation and the position of the atoms relative to the interface. The collective amplitudes obey the integro-differential equations
	\begin{equation}
		\label{eq8}
		\dot{C}_l(t) = \int_{0}^{t} \dd{t^\prime} \, f_l (t,t^\prime) \, C_l(t^\prime), \quad l=s,a,
	\end{equation}
	where the memory kernel is
	\begin{equation}
		\label{eq9}
		f_l (t,t^\prime) = - \frac{\kappa^2_l}{2} \exp\left[-\left(\frac{\eta}{2} + i\delta\right)(t-t^\prime)\right].
	\end{equation}
	Here, $\delta = \omega_s - \omega_a$ is the detuning between the atomic transition and the plasmon-field frequency, while $\eta = \eta_e = \eta_m$ denotes the Ohmic loss rate. The memory kernel describes the nonlocal-in-time influence of the structured electromagnetic reservoir on each collective mode. Its exponential form reflects the finite correlation time of the surface-plasmon reservoir and gives rise to the non-Markovian evolution of the collective amplitudes. The coupling strengths of the symmetric and antisymmetric collective states to the surface-plasmon field are
	\begin{equation}
		\label{eq10}
		\begin{split}
			\kappa_s = \Omega_0 \sqrt{1+U(x_{21},z_0)},\\
			\kappa_a = \Omega_0 \sqrt{1-U(x_{21},z_0)},
		\end{split}
	\end{equation}
	Here, $\Omega_0$ denotes the bare atom–surface-plasmon coupling strength, while $U(x_{21},z_0)$ characterizes the plasmon-mediated interaction between the two atoms through their coupling to the common field. The two collective channels therefore respond differently to changes in the atomic geometry. In particular, as $U(x_{21},z_0)$ approaches unity, the symmetric-channel coupling increases whereas the antisymmetric-channel coupling becomes progressively suppressed. This tunable imbalance between the collective channels plays a central role in determining the subsequent excitation dynamics.
	
	The bare coupling $\Omega_0$ is determined by the material-assisted spontaneous-emission properties and is given in the present model by
	\begin{equation}
		\label{eq11}
		\Omega_0 = \left[\frac{\left(3+4\pi^2 \abs{\text{Re}[\mu_1(\omega_s)]}(2z_0/\lambda_s)^2\right)\omega_s \Gamma_0}{64\pi^3(2z_0/\lambda_s)^3}\right],
	\end{equation}
	where $\Gamma_0$ is the free-space spontaneous-emission rate. Also, \(\lambda_s=2\pi c/\omega_s\) is the free-space wavelength corresponding to the surface-plasmon resonance frequency \(\omega_s\).
	
	The function $U(x_{21},z_0)$, given explicitly in terms of Gaussian hypergeometric functions, describes the plasmon-mediated interaction between the two atoms. 
	The Laplace-transform solution gives the collective amplitudes as
	\begin{equation}
		\label{eq12}
		C_l(t) = \frac12 C_l(0) e^{-\frac12 i\delta t}\left[ \left(1 + \frac{\chi e^{i\beta}}{\tilde{\kappa}_l}\right)e^{-(\frac14 \eta-\tilde{\kappa}_l)t} + \left(1 - \frac{\chi e^{i\beta}}{\tilde{\kappa}_l}\right)e^{-(\frac14 \eta +\tilde{\kappa}_l)t}\right],
	\end{equation}
	where
	\begin{equation}
		\label{eq13}
		\tilde{\kappa}_l = \sqrt{\left(\chi e^{i\beta}\right)^2 - \kappa^2_l},
	\end{equation}
	with $\chi = \sqrt{\eta^2 + 4\delta^2}/4$ and	$\beta = \arctan(2\delta/\eta)$.
	The individual amplitudes $C_1(t)$ and $C_2(t)$ are subsequently recovered from 
	\begin{equation}
		\label{eq14}
		\begin{split}
			C_1(t) = \frac{C_s(t) + C_a(t)}{\sqrt{2}},\\
			C_2(t) = \frac{C_s(t) - C_a(t)}{\sqrt{2}}.
		\end{split}
	\end{equation}
	The resulting competition between the two collective channels determines the subsequent energy transfer from the charger to the battery and the exchange of excitation with the structured reservoir. In particular, the battery amplitude is determined by the difference between the symmetric and antisymmetric amplitudes, so that their relative magnitudes and phases directly govern the excitation transferred to the battery.
	
	By calculating $C_1(t)$ and $C_2(t)$, we obtain the explicit form of the reduced density matrix of the system in the standard product basis $\ket{1} = \ket{e_A,e_B}$, $\ket{2} = \ket{e_A,g_B}$, $\ket{3} = \ket{g_A,e_B}$, and $\ket{4} = \ket{g_A,g_B}$:
	\begin{equation}\label{eq15}
		\rho(t) = 
		\begin{pmatrix}
			0 & 0 & 0 & 0\\
			0 & \rho_{22}(t) & \rho_{23}(t) & 0\\
			0 & \rho_{32}(t) & \rho_{33}(t) & 0\\
			0 & 0 & 0 & \rho_{44}(t)
		\end{pmatrix}.
	\end{equation}
	For the initial state specified in Eq.~\eqref{eq5}, the nonzero elements of the two-qubit density matrix are given by
	\begin{align}
		\label{eq16}
		\begin{split}
			\rho_{22}(t) &= \abs{C_1(t)}^2,\\
			\rho_{33}(t) &= \abs{C_2(t)}^2,\\
			\rho_{44}(t) &= 1 - \rho_{22}-\rho_{33},\\
			\rho_{23}(t) &= \rho_{32}^\ast = C_1(t)C_2^\ast(t).\\
		\end{split}
	\end{align}
	The reduced density matrices of the charger and battery at time \(t\) are obtained by taking the partial trace over the other atom, namely $\rho_A(t)=\Tr_B[\rho_{AB}(t)]$ and $\rho_B(t)=\Tr_A[\rho_{AB}(t)]$, respectively, using Eq.~\eqref{eq15}:
	\begin{subequations}
		\begin{equation}\label{eq17a}
			\rho_A (t)  = \abs{C_1(t)}^2 \ketbra{e_A}{e_A} + \left(1- \abs{C_1(t)}^2\right) \ketbra{g_A}{g_A},
		\end{equation}
		\begin{equation}\label{eq17b}
			\rho_B (t) = \abs{C_2(t)}^2 \ketbra{e_B}{e_B} + \left(1- \abs{C_2(t)}^2\right) \ketbra{g_B}{g_B}.
		\end{equation}
	\end{subequations}
	The reduced states in Eqs.~\eqref{eq17a} and \eqref{eq17b} show that the charger and battery dynamics are completely determined by the corresponding excitation probabilities, $\abs{C_1(t)}^2$ and $\abs{C_2(t)}^2$, respectively. In particular, the battery excitation probability, $\abs{C_2(t)}^2$, provides the central dynamical quantity for characterizing energy storage and ergotropy in Sec. \ref{sec4}. Meanwhile, the collective amplitudes $C_s(t)$ and $C_a(t)$ also determine the distinguishability dynamics examined in Sec. \ref{sec3}. Thus, the collective-mode evolution provides the common dynamical basis for connecting information backflow with the energetic performance of the quantum battery.

	\section{Non-Markovianity and Information Backflow}\label{sec3}
	To characterize information backflow in the charger–battery system, we employ the trace-distance-based approach introduced by Breuer, Laine, and Piilo (BLP) \cite{Breuer2009BLP}. This approach quantifies the distinguishability between two quantum states and identifies information backflow through intervals in which their trace distance increases during the evolution. Since the trace distance is contractive under completely positive and trace-preserving dynamical maps, an increase in distinguishability indicates a departure from Markovian information flow.
	
	\subsection{BLP Measure and Analytical Reduction of the Initial-State Dependence}\label{sec3.1}
	Consider two initial states of the two-atom system, $\rho_1(0)$ 
	and $\rho_2(0)$, evolving into $\rho_1(t)$ and $\rho_2(t)$, 
	respectively. Their distinguishability is quantified by the 
	trace distance
	\begin{equation}
		D[\rho_1(t),\rho_2(t)]
		= \frac{1}{2}\operatorname{Tr}
		\left|\rho_1(t)-\rho_2(t)\right|,
		\label{eq18}
	\end{equation}
	where $|X|=\sqrt{X^\dagger X}$ denotes the matrix absolute 
	value, and $\|X\|_1=\operatorname{Tr}|X|$ denotes the trace 
	norm. The rate of change of the trace distance is defined as
	\begin{equation}
		\sigma[t,\rho_1(0),\rho_2(0)]
		= \frac{d}{dt}D[\rho_1(t),\rho_2(t)].
		\label{eq19}
	\end{equation}
	
	Positive values of $\sigma(t)$ indicate an increase in the 
	distinguishability of the two states and are associated with 
	information backflow from the environment to the system. 
	The BLP measure is therefore defined as
	\begin{equation}
		\mathcal{N}
		= \max_{\rho_1(0),\rho_2(0)}
		\int_{\sigma(t)>0}\sigma(t)\,dt,
		\label{eq20}
	\end{equation}
	where the maximization is taken over the admissible pairs 
	of initial states. A nonzero value of $\mathcal{N}$ indicates 
	the occurrence of information backflow, whereas its magnitude 
	quantifies the total increase in distinguishability over 
	the evolution.
	
	In the present model, the initial two-atom states are restricted 
	to the single-excitation subspace spanned by 
	$\{|e_Ag_B\rangle,|g_Ae_B\rangle\}$, owing to excitation-number 
	conservation in the total system under the rotating-wave 
	approximation. We therefore restrict the optimization to 
	orthogonal pure-state pairs within this subspace. A general 
	pair can be parameterized as
	\begin{equation}
		\begin{aligned}
			|\psi_1(0)\rangle
			&= \cos\frac{\theta}{2}|e_Ag_B\rangle
			+ e^{i\phi}\sin\frac{\theta}{2}|g_Ae_B\rangle,
			\\
			|\psi_2(0)\rangle
			&= -e^{-i\phi}\sin\frac{\theta}{2}|e_Ag_B\rangle
			+ \cos\frac{\theta}{2}|g_Ae_B\rangle,
		\end{aligned}
		\label{eq21}
	\end{equation}
	where $0\leq\theta\leq\pi$ and $0\leq\phi<2\pi$. 
	This parameterization satisfies normalization and orthogonality 
	for all allowed values of $\theta$ and $\phi$.
	
	Within the single-excitation subspace, the evolution is 
	described by the matrix
	\begin{equation}
		M(t)=
		\begin{pmatrix}
			u(t) & v(t) \\
			v(t) & u(t)
		\end{pmatrix},
		\label{eq222}
	\end{equation}
	where $u(t)=(G_s(t)+G_a(t))/2$ and $v(t)=(G_s(t)-G_a(t))/2$. Here, $G_s(t)$ and $G_a(t)$ are the probability amplitudes 
	associated with the symmetric and antisymmetric collective 
	modes, respectively. The difference between the two initial 
	density matrices is
	\begin{equation}
		\begin{aligned}
			\Delta\rho(0)
			&= |\psi_1(0)\rangle\langle\psi_1(0)|
			- |\psi_2(0)\rangle\langle\psi_2(0)|
			\\
			&=
			\begin{pmatrix}
				\cos\theta & e^{-i\phi}\sin\theta \\
				e^{i\phi}\sin\theta & -\cos\theta
			\end{pmatrix}.
		\end{aligned}
		\label{eq22}
	\end{equation}
	
	The corresponding difference in the excited-state sector 
	at time $t$ is $R(t)=M(t)\Delta\rho(0)M^\dagger(t)$. Using the structure of $M(t)$, its trace and determinant 
	are obtained as $\operatorname{Tr}R(t)
		= 4\operatorname{Re}\left[u^*(t)v(t)\right]
		\sin\theta\cos\phi$, and $\det R(t)=-|G_s(t)G_a(t)|^2$.
	
	The full two-atom density-matrix difference also contains 
	the population difference in the ground state 
	$|g_Ag_B\rangle$, which is equal to 
	$-\operatorname{Tr}R(t)$. Consequently, the trace distance 
	of the complete two-atom states is
	\begin{equation}
		D(t)=\frac{1}{2}
		\left[
		\|R(t)\|_1
		+ \left|\operatorname{Tr}R(t)\right|
		\right].
		\label{eq23}
	\end{equation}
	Since $R(t)$ is a Hermitian $2\times2$ matrix with a 
	nonpositive determinant, its trace norm can be expressed as
	\begin{equation}
		\|R(t)\|_1
		= \sqrt{
			[\operatorname{Tr}R(t)]^2-4\det R(t)
		}.
		\label{eq24}
	\end{equation}
	Furthermore,
	\begin{equation}
		\operatorname{Re}\left[u^*(t)v(t)\right]
		= \frac{|G_s(t)|^2-|G_a(t)|^2}{4}.
		\label{eq25}
	\end{equation}
	
	These relations allow the trace distance to be written in 
	a compact form by introducing the dimensionless initial-state 
	parameter
	\begin{equation}
		x=|\sin\theta\cos\phi|,
		\qquad 0\leq x\leq1,
		\label{eq26}
	\end{equation}
	together with the dynamical functions
	\begin{equation}
		\begin{aligned}
			A(t)&=|G_s(t)G_a(t)|,\\
			B(t)&=\frac{1}{2}
			\left||G_s(t)|^2-|G_a(t)|^2\right|.
		\end{aligned}
		\label{eq27}
	\end{equation}
	The resulting trace distance is
	\begin{equation}
		D(t;x)=\sqrt{A^2(t)+B^2(t)x^2}+B(t)x.
		\label{eq28}
	\end{equation}
	
	Equation~\eqref{eq28} shows that the dependence of the trace 
	distance on the two parameters specifying the initial-state 
	pair reduces to a single scalar variable, $x$. Thus, different 
	orthogonal initial-state pairs that yield the same value of 
	$x$ produce identical trace-distance dynamics for the 
	present model.
	
	The information-flow rate follows by differentiating 
	Eq.~\eqref{eq28} with respect to time:
	\begin{equation}
		\sigma(x,t)=
		\frac{
			A(t)\dot{A}(t)+B(t)\dot{B}(t)x^2
		}{
			\sqrt{A^2(t)+B^2(t)x^2}
		}
		+x\dot{B}(t),
		\label{eq29}
	\end{equation}
	where the dots denote time derivatives. This expression is 
	understood at points where the functions $A(t)$ and $B(t)$ 
	are differentiable and the denominator is nonzero; at isolated 
	zeros or crossings associated with the absolute values, the 
	corresponding one-sided derivatives of the trace distance 
	can be used.
	
	For a fixed initial-state pair characterized by $x$, the 
	accumulated information backflow is therefore
	\begin{equation}
		\mathcal{N}(x)
		= \int_{\sigma(x,t)>0}\sigma(x,t)\,dt.
		\label{eq30}
	\end{equation}
	
	The optimization over orthogonal pure-state pairs in the 
	single-excitation subspace consequently reduces to a 
	one-dimensional maximization:
	\begin{equation}
		\mathcal{N}_{\mathrm{opt}}
		= \max_{0\leq x\leq1}\mathcal{N}(x).
		\label{eq31}
	\end{equation}
	This reduction provides a direct way to identify the optimal 
	initial-state pair for any given set of dynamical parameters. 
	In particular, the two endpoints of the allowed interval 
	correspond to physically distinct choices. For $x=0$, 
	Eq.~\eqref{eq28} reduces to
	\begin{equation}
		D(t;0)=|G_s(t)G_a(t)|,
		\label{eq32}
	\end{equation}
	which includes the orthogonal product-state pair $(|e_Ag_B\rangle,|g_Ae_B\rangle)$. For $x=1$, the trace distance becomes 
		
	\begin{equation}
		D(t;1)=
		\max\left\{|G_s(t)|^2,|G_a(t)|^2\right\},
		\label{eq33}
	\end{equation}
	corresponding to the symmetric--antisymmetric pair, $|s\rangle=
		(|e_Ag_B\rangle+|g_Ae_B\rangle)/\sqrt{2}$ and $|a\rangle= (|e_Ag_B\rangle-|g_Ae_B\rangle)\sqrt{2}$.
	
	Although these two pairs provide useful limiting cases, the maximum of $\mathcal{N}(x)$ is not assumed to occur at either endpoint. Its location must be determined from the dynamics for each parameter set. Moreover, the optimal pair need not be unique: all initial-state pairs satisfying  $x=x_{\mathrm{opt}}$ generate the same trace-distance evolution.
	
	The optimization in Eq.~\eqref{eq31} is restricted to orthogonal pure-state pairs in the single-excitation subspace. Accordingly, $\mathcal{N}_{\mathrm{opt}}$ denotes the optimized BLP measure within this dynamically accessible sector, rather than an optimization over arbitrary states of the full two-qubit Hilbert space.
	
	The distinction between information revivals and genuine information backflow is particularly relevant to the present model. The electromagnetic environment is initially prepared in its vacuum state, which is pure, and is initially uncorrelated with the two-atom system. Moreover, the joint atom–field evolution is unitary under the Hamiltonian in Eq.~\eqref{eq1}. Buscemi et al. \cite{Buscemi2025} showed that, for an initially pure environment, any revival of information distinguishability cannot be explained by a noncausal mechanism involving an inert environmental extension. Consequently, the positive intervals of the trace-distance rate identified by the BLP analysis of the complete two-atom system correspond, within the present system–environment model, to genuine information backflow from the electromagnetic environment to the joint atom–battery subsystem. This interpretation applies to the complete two-atom dynamics and does not, by itself, establish genuine information backflow at the level of the battery alone, which is examined separately in Sec.~\ref{sec3.3}.

	\subsection{Comparison with the symmetric–antisymmetric pair}\label{sec3.2}
	The symmetric and antisymmetric collective states provide natural probes of the two collective decay channels because they evolve independently with amplitudes $G_s(t)$ and $G_a(t)$, respectively. Their associated trace distance corresponds to the endpoint $x=1$ of Eq.~\eqref{eq28}. We therefore compare the BLP measure for this pair, $\mathcal N_{s/a}=\mathcal N(1)$, with the optimized value $\mathcal N_{\mathrm{opt}}=\mathcal N(x_{\mathrm{opt}})$. This comparison identifies the extent to which the collective-mode pair captures the information backflow accessible to orthogonal pure-state pairs in the single-excitation subspace.
	
	\begin{figure}[H]
		\centering
		\includegraphics[width= \linewidth]{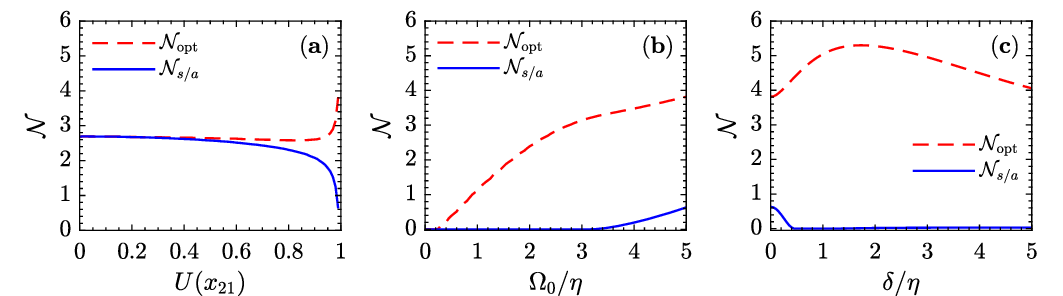}
		\caption{Comparison of the optimized BLP measure
			$\mathcal{N}{\mathrm{opt}}=\mathcal{N}(x_{\mathrm{opt}})$ with the measure for the symmetric--antisymmetric initial-state pair,
			$\mathcal{N}_{s/a}=\mathcal{N}(1)$,
			as functions of (a) $U(x_{21},z_0)$,
			(b) $\Omega_0/\eta$, and (c) $\delta/\eta$.
			For each parameter configuration, $x_{\mathrm{opt}}$ is determined independently by maximizing 
			$\mathcal{N}(x)$ over$0\leq x\leq1$.
			The fixed parameters are
			(a) $\Omega_0=5\eta$ and $\delta=0$;
			(b) $U(x_{21},z_0)=0.99$ and $\delta=0$;
			and (c) $U(x_{21},z_0)=0.99$ and $\Omega_0=5\eta$.
			}
		\label{fig2}
	\end{figure}
	Figure \ref{fig2} shows the dependence of these two measures on the interatomic interaction parameter $U(x_{21},z_0)$, the atom–surface-plasmon coupling strength $\Omega_0/\eta$, and the detuning $\delta/\eta$. In Fig. \ref{fig2}(a), the two measures coincide at (U=0), where the symmetric and antisymmetric channels have equal coupling strengths and their amplitudes evolve identically. In this limit, $G_s(t)=G_a(t)$, so that $B(t)=0$ and Eq.~\eqref{eq28} becomes independent of $x$. Consequently, all admissible initial-state pairs yield the same trace-distance dynamics. As $U$ increases, the two collective channels become progressively inequivalent, and the optimized and symmetric–antisymmetric measures separate. The decrease of $\mathcal N_{s/a}$ reflects the suppression of information backflow detected by the collective-mode pair. By contrast, the optimized measure remains appreciable and increases sharply as $U$ approaches unity.
	
	This behavior follows from the dependence of the collective coupling strengths on $U$, namely $\kappa_s=\Omega_0\sqrt{1+U}$ and $\kappa_a=\Omega_0\sqrt{1-U}$. As $U$ approaches unity, the antisymmetric mode becomes weakly coupled to the plasmonic reservoir, whereas the symmetric mode remains strongly coupled. In the limiting case $U\to1$, the antisymmetric amplitude becomes approximately stationary over the relevant time interval. For the symmetric–antisymmetric pair, the trace distance is $D(t;1)=\max{|G_s(t)|^2,|G_a(t)|^2}$. When the weakly coupled antisymmetric amplitude dominates this expression, the trace distance changes only slightly, resulting in a small BLP measure. The optimized pair can instead probe the product $D(t;0)=|G_s(t)G_a(t)|$, which retains the oscillatory dynamics of the symmetric channel while the antisymmetric amplitude remains finite. The resulting revivals lead to a substantially larger accumulated information backflow.
	
	The dependence on the atom–surface-plasmon coupling strength is presented in Fig.\ref{fig2} (b). For the fixed interaction parameter $U=0.99$, increasing $\Omega_0/\eta$ enhances the optimized BLP measure. A stronger coupling increases the dynamical response of the collective amplitudes to the structured reservoir and makes their oscillatory evolution more pronounced. The resulting revivals of the trace distance increase the accumulated positive variation. The symmetric–antisymmetric measure remains much smaller over most of the displayed range, indicating that the collective-mode pair does not fully capture the information backflow associated with the coupled dynamics. Its increase at the largest coupling strengths reflects the fact that the weakly coupled antisymmetric channel is no longer completely insensitive to the reservoir dynamics.
	
	Figure \ref{fig2}(c) shows a nonmonotonic dependence on the detuning. The optimized measure first increases with $\delta/\eta$, reaches a maximum at an intermediate detuning, and then decreases as the detuning becomes larger. Detuning changes the relative phase and oscillation frequencies of the collective amplitudes through the complex dynamical parameter entering their solutions. Consequently, it modifies the timing and magnitude of the trace-distance revivals. At intermediate detuning, these changes favor larger positive variations of the trace distance, whereas at larger detuning the accumulated backflow is reduced. Throughout this parameter range, $\mathcal N_{s/a}$ remains considerably smaller than $\mathcal N_{\mathrm{opt}}$. Thus, the difference between the two measures is not restricted to variations in the interatomic interaction; it also persists when the coupling strength and the spectral detuning are changed.
	
	The accumulated BLP measure does not, by itself, reveal when information returns to the two-atom system or how the instantaneous information flow depends on the initial-state pair. To examine these features, we next compare the time-dependent rates $\sigma_{\mathrm{opt}}(t)=\sigma(x_{\mathrm{opt}},t)$ and $\sigma_{s/a}(t)=\sigma(1,t)$. Positive and negative values correspond, respectively, to intervals of increasing and decreasing distinguishability. The positive portions of these curves contribute to the BLP measure, whereas the negative portions describe the loss of distinguishability during the intervening intervals.

	\begin{figure}[H]
		\centering
		\includegraphics[width= 1\linewidth]{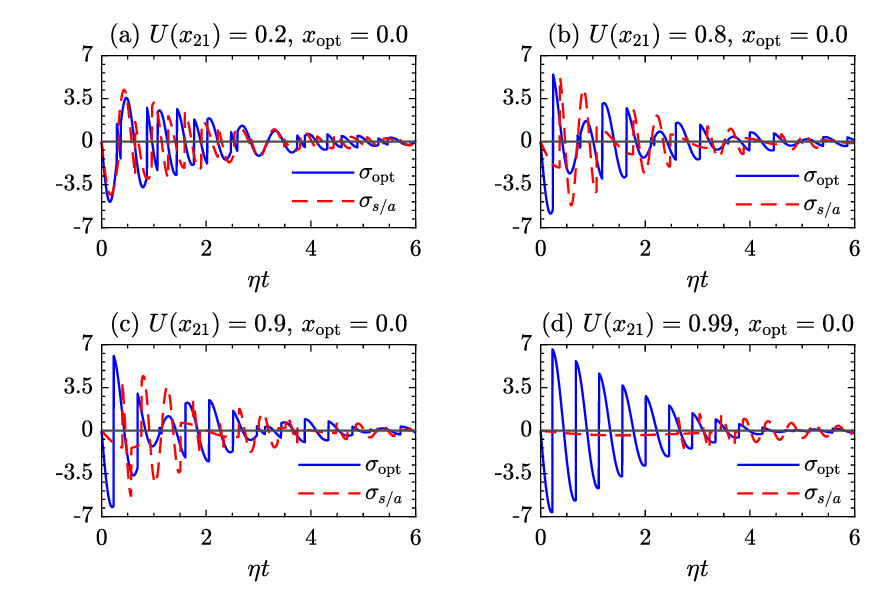}
		\caption{Time-dependent information-flow rates $\sigma_{\mathrm{opt}}(t)$ and
			$\sigma_{s/a}(t)$ for the optimized and symmetric–antisymmetric initial-state pairs, respectively, as functions of the scaled time $\eta t$ for (a) $0.2$, (b) $0.8$, (c) $0.9$, and (d) $0.99$.
			The corresponding optimal parameter $x_{\mathrm{opt}}=0$ in all panels. The other parameters are $\Omega_0=5\eta$ and $\delta=0$.}
		\label{fig3}
	\end{figure}
	Figure \ref{fig3} compares the two rates for different values of $U(x_{21},z_{0})$, with $\Omega_{0}=5\eta$ and $\delta=0$. For all four interaction strengths shown, the optimization yields $x_{\mathrm{opt}}=0$. The optimized rate is therefore the time derivative of $|G_s(t)G_a(t)|$, whereas the symmetric–antisymmetric rate is obtained from the derivative of $\max{|G_s(t)|^2,|G_a(t)|^2}$. At relatively small $U$, the two rates exhibit comparable oscillatory structures because the collective channels have similar coupling strengths. As $U$ increases, their amplitudes and temporal profiles become increasingly different. This separation is particularly pronounced at $U=0.99$: the optimized rate retains substantial oscillations, while the symmetric–antisymmetric rate remains close to zero. In this regime, the weakly coupled antisymmetric mode changes slowly, and its contribution keeps the trace distance of the $s/a$ pair nearly constant. The optimized pair, in contrast, remains sensitive to the oscillatory evolution of the symmetric channel. The comparison shows that the suppression of $\sigma_{s/a}(t)$ does not imply the absence of information backflow in the two-atom system; rather, it reflects the limited sensitivity of this particular initial-state pair to the dominant dynamical variations.

	\begin{figure}[H]
		\centering
		\includegraphics[width= 1\linewidth]{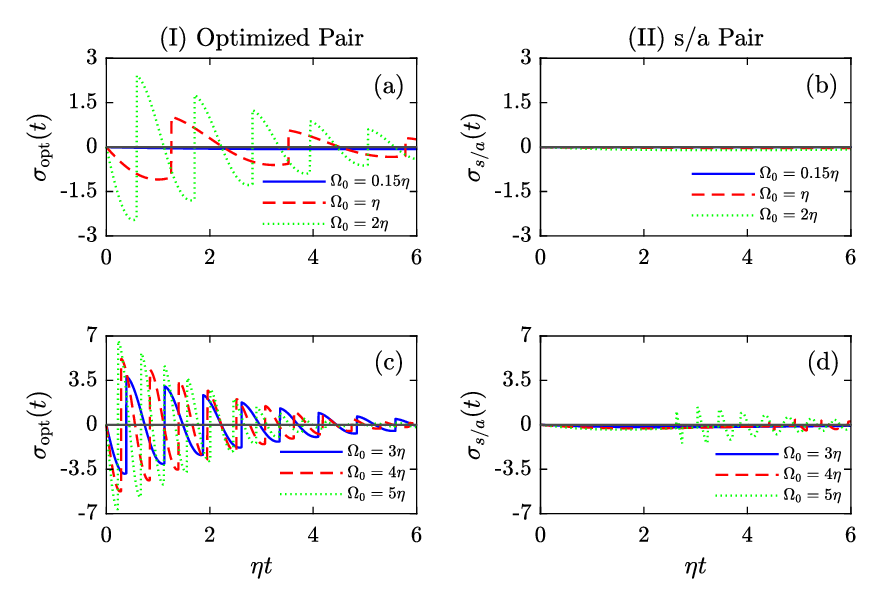}
		\caption{Time-dependent information-flow rates
			$\sigma_{\mathrm{opt}}(t)$ (left column) and $\sigma_{s/a}(t)$ (right column) as functions of the scaled time	$\eta t$ for different atom–surface-plasmon coupling strengths: $\Omega_0=0.15\eta,\eta,2\eta,3\eta,4\eta,$ and $5\eta$. The optimal parameter $x_{\mathrm{opt}}$ is independently determined for each coupling strength. In all panels, $U(x_{21},z_0)=0.99$ and $\delta=0$.}
		\label{fig4}
	\end{figure}
	The effect of the atom–surface-plasmon coupling strength on the instantaneous information-flow rates is examined in Fig.~\ref{fig4} for $U=0.99$ and $\delta=0$. The left column displays $\sigma_{\mathrm{opt}}(t)$, while the right column shows $\sigma_{s/a}(t)$. As $\Omega_{0}$ increases, the oscillations of the optimized rate become more pronounced and occur on shorter time scales. This behavior is consistent with the increase of both collective coupling strengths with $\Omega_{0}$, which enhances the dynamical exchange between the atoms and the structured plasmonic reservoir. The corresponding trace-distance dynamics develops more pronounced revivals, producing larger positive and negative excursions of the information-flow rate. The response of the symmetric–antisymmetric pair is substantially weaker, particularly at small and intermediate coupling strengths. At larger $\Omega_{0}$, its rate develops visible oscillatory features, indicating that the antisymmetric channel, although weakly coupled for $U=0.99$, can acquire a measurable dynamical response as the overall atom–surface-plasmon coupling is increased. Nevertheless, its contribution remains smaller than that detected by the optimized pair.

	\begin{figure}[H]
		\centering
		\includegraphics[width= 1\linewidth]{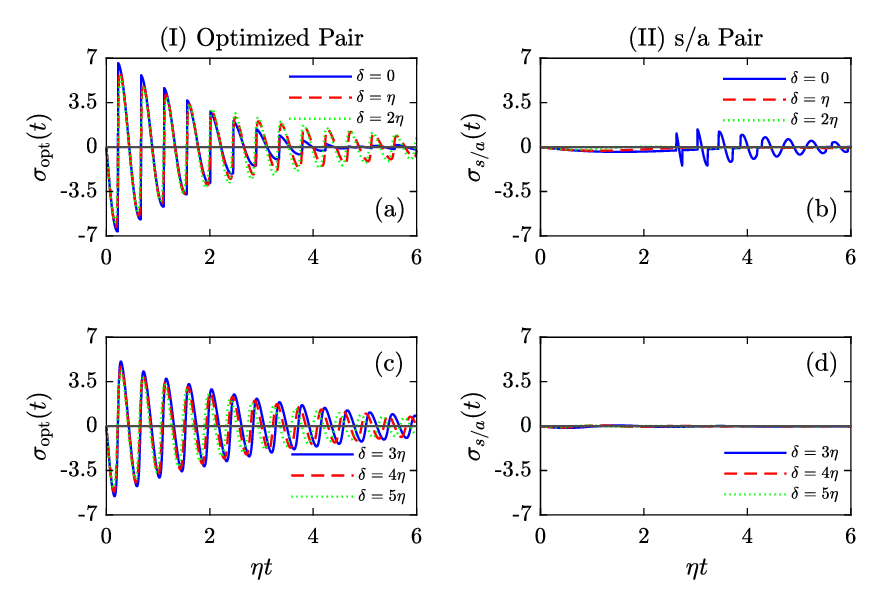}
		\caption{Time-dependent information-flow rates
			$\sigma_{\mathrm{opt}}(t)$ (left column) and $\sigma_{s/a}(t)$ (right column) as functions of the scaled time $\eta t$ for different detunings $\delta=0,\eta,2\eta,3\eta,4\eta,$ and $5\eta$. The optimal parameter $x_{\mathrm{opt}}$ is independently determined for each detuning. In all panels $U(x_{21},z_0)=0.99$ and $\Omega_0=5\eta$.}
		\label{fig5}
	\end{figure}
	Finally, Fig. \ref{fig5} illustrates the effect of detuning on the instantaneous information-flow rates for $U=0.99$ and $\Omega_0=5\eta$. The optimized rate exhibits oscillatory positive and negative intervals over the full range of detunings considered. Changing $\delta$ modifies the phase and temporal structure of the collective amplitudes, thereby changing the timing and magnitude of the trace-distance revivals. The resulting variations are not captured by a simple monotonic dependence on detuning. In comparison, the rate associated with the symmetric–antisymmetric pair remains much smaller and is nearly zero for several of the displayed detunings. This difference is consistent with the weak dynamical response of the antisymmetric channel at $U=0.99$. Taken together, Figs. \ref{fig3}–\ref{fig5} show that the optimized initial-state pair provides a more sensitive probe of information backflow over the parameter ranges considered, while the symmetric–antisymmetric pair can substantially underestimate the information returning to the two-atom system.
	
	\subsection{Battery-accessible information backflow}\label{sec3.3}
	The information backflow identified from the BLP analysis of the complete two-atom subsystem does not necessarily remain fully accessible to the battery. To investigate this distinction, we examine the distinguishability of the battery states generated by the two orthogonal initial preparations $|eg\rangle$ and $|ge\rangle$. These states correspond, respectively, to initially exciting the charger atom (A) and the battery atom (B), and therefore provide a physically relevant comparison of the information dynamics associated with the two atoms.
	
	The reduced state of the battery is obtained by tracing out the charger,
	$ \rho_B(t)=\operatorname{Tr}_{A}[\rho_{AB}(t)] $ [Eq.~\eqref{eq18}]. Within the single-excitation dynamics considered here, this state is diagonal in the energy basis. For the two selected initial preparations, the battery-level trace distance is consequently given by
	
	\begin{equation}\label{eq34}
		D_B(t)=\frac{1}{2}
		\left|\rho_B^{(eg)}(t)-\rho_B^{(ge)}(t)\right|_1
		=\left|P_B^{(eg)}(t)-P_B^{(ge)}(t)\right|
	\end{equation}
	
	where $P_B^{(eg)}(t)$ and $P_B^{(ge)}(t)$ denote the battery excitation probabilities for the initial states $|eg\rangle$ and $|ge\rangle$, respectively. Using the symmetric and antisymmetric collective amplitudes introduced in Sec.\ref{sec2}, the corresponding battery excitation probabilities can be expressed as
	
	\begin{equation}\label{eq35}
		P_B^{(eg)}(t)=\frac{1}{4}|G_s(t)-G_a(t)|^2,
		\qquad
		P_B^{(ge)}(t)=\frac{1}{4}|G_s(t)+G_a(t)|^2.
	\end{equation}
	
	Substitution into Eq.~\eqref{eq24} yields
	\begin{equation}
		\label{eq36}
		D_B(t)=\left|\operatorname{Re}
		\left[G_s(t)G_a^*(t)\right]\right|.
	\end{equation}
	
	For the selected pair $(|eg\rangle,|ge\rangle)$, the corresponding global trace distance is $D_{AB}(t;0)=|G_s(t)G_a(t)|$, as follows from Eq. \ref{eq32}. However, the trace distance between the reduced battery states is $D_B(t)=|\operatorname{Re}[G_s(t)G_a^*(t)]|$. These quantities are generally different because tracing out the charger changes the distinguishability accessible to measurements on the battery. In particular, the battery-level trace distance retains the real part of the interference between the collective amplitudes and therefore depends explicitly on their relative phase.
	
	The battery-level distinguishability is thus determined not only by the magnitudes of the symmetric and antisymmetric collective amplitudes but also by their mutual interference. Unlike a description based solely on the individual survival probabilities of the two collective modes, the selected initial-state pair probes the phase-sensitive contribution arising from the two collective excitation pathways. The resulting trace distance therefore reflects how these pathways interfere in determining the excitation transferred to atom $B$.
	
	To quantify the cumulative information backflow accessible to the battery, we consider the temporal variation of the battery trace distance $D_B(t)$. Its time derivative, $\sigma_B(t)$, describes the instantaneous rate of change in the distinguishability between the two reduced battery states. Positive values of $\sigma_B(t)$ correspond to intervals in which this distinguishability increases, indicating a recovery of information about the initial preparation at the battery level. The accumulated battery-accessible information backflow is therefore defined by integrating $\sigma_B(t)$ over the intervals in which it is positive:
	\begin{equation}
		\label{eq37}
		\mathcal{I}_B^{(eg/ge)} = \int_{\sigma_B(t)>0}\sigma_B(t)dt,\qquad
		\sigma_B(t)=\frac{dD_B(t)}{dt}.
	\end{equation}
	Here, $\mathcal I_B^{(eg/ge)}$ quantifies the total positive variation of the trace distance between the reduced battery states for the specified initial-state pair $(|eg\rangle,|ge\rangle)$. Its interpretation requires distinguishing the recovery of distinguishability at the battery level from genuine information backflow into the battery. In the two preparations considered here, the initial state of the charger differs: atom A is initially excited in the first preparation and in its ground state in the second. Consequently, the charger does not have a common initial preparation in the two experiments and cannot be treated as part of a fixed environment generating a single reduced dynamical map for the battery. The increase of $D_B(t)$ therefore characterizes the recovery of distinguishability between these particular global preparations as accessible through measurements on atom B. It does not, by itself, establish genuine information transfer from the effective environment of the battery, consisting of the charger and the electromagnetic field, to the battery. In particular, the initially pure state of the electromagnetic field is not sufficient to invoke the pure-environment result of Ref. \cite{Buscemi2025} for the reduced battery dynamics, because the initial state of the charger is not held fixed. Accordingly, $\mathcal I_B^{(eg/ge)}$ is retained as a pair-specific measure of battery-accessible distinguishability recovery, rather than being identified with a genuine BLP measure of the battery alone.

	\begin{figure}[H]
		\centering
		\includegraphics[width= 1\linewidth]{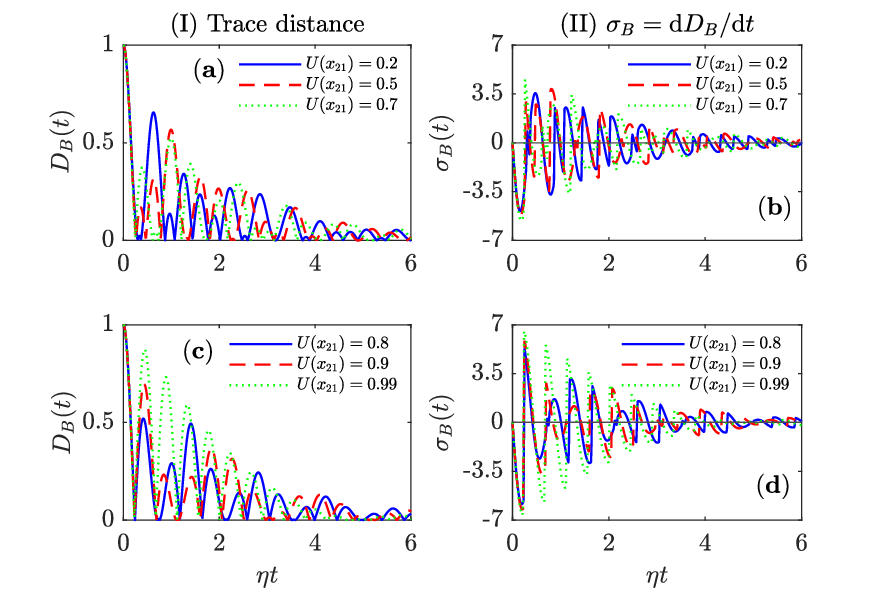}
		\caption{Time evolution of the trace distance of the battery $D_{B}$ and its time derivative $\sigma_{B}$ for the initial-state pair $ |eg\rangle $ and $|ge\rangle $ for different values of interaction strength between atoms, i.e., $U\left(x_{21},z_0\right)$. Here, $\Omega_0 = 5\eta$ and $\delta = 0$.}
		\label{fig6}
	\end{figure}
	Figure~\ref{fig6} shows the time evolution of the battery trace distance $D_B(t)$ and its time derivative $\sigma_B(t)$ for different values of the interatomic coupling parameter $U(x_{21},z_0)$, with $\Omega_0=5\eta$ and $\delta=0$. The trace distance exhibits damped oscillations, indicating successive losses and recoveries of distinguishability between the two selected initial preparations. Both the oscillation amplitudes and their temporal distribution depend strongly on the interatomic coupling. For the smaller values of $U(x_{21},z_0)$, the trace distance displays relatively rapid oscillations followed by a gradual decay. As the interatomic coupling increases, the oscillatory pattern changes, and the distinguishability revivals become redistributed over time. In particular, the curves for $U(x_{21},z_0)=0.8,0.9,$ and $0.99$ exhibit increasingly distinct revival patterns, showing that the battery-level information dynamics are sensitive to the degree of asymmetry between the collective channels. This behavior originates from the dependence of the collective coupling strengths on the interatomic parameter,
	$\kappa_s=\Omega_0\sqrt{1+U},\qquad
	\kappa_a=\Omega_0\sqrt{1-U}.$
	Increasing $U$ enhances the coupling of the symmetric mode while suppressing that of the antisymmetric mode. The two collective amplitudes therefore evolve on increasingly different dynamical timescales. Since the battery trace distance is determined by the real part of their interference, changes in both their relative amplitudes and relative phase modify the occurrence and strength of the distinguishability revivals. The positive intervals of $\sigma_B(t)$ consequently identify periods in which the evolving collective excitations combine to restore distinguishability at the battery. Thus, the interatomic coupling provides a means of controlling the temporal structure of battery-accessible information backflow.

	\begin{figure}[H]
		\centering
		\includegraphics[width= 1\linewidth]{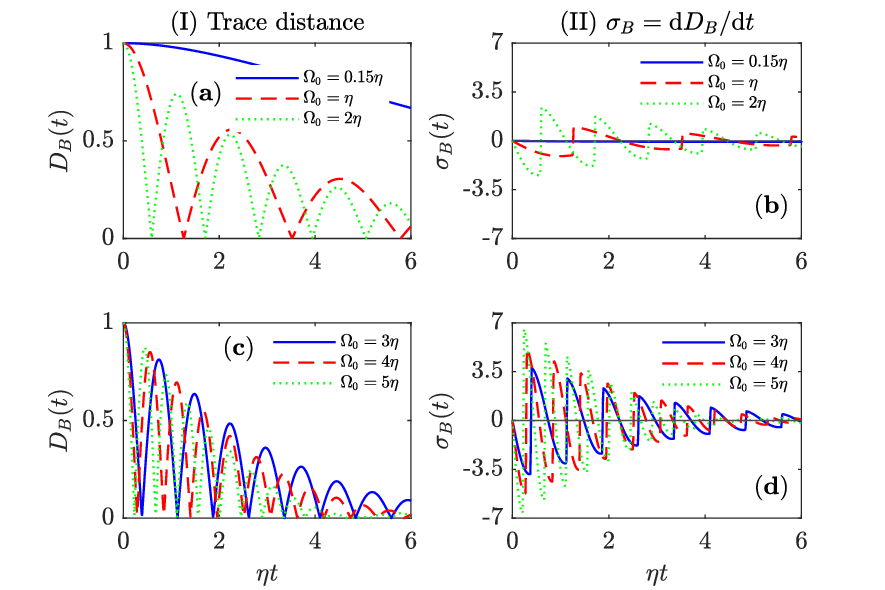}
		\caption{Time evolution of the trace distance $D_{B}$ and its time derivative $\sigma_{B}$ for the initial-state pair $ |eg\rangle $ and $|ge\rangle $ for different values of  coupling strength to the SP field, $\Omega_0$. Here, $U\left(x_{21},z_0\right) = 0.99$ and $\delta = 0$.}
		\label{fig7}
	\end{figure}
	Figure~\ref{fig7} illustrates the effect of the atom–surface-plasmon coupling strength $\Omega_0$ on the battery trace distance and its time derivative, for $U(x_{21},z_0)=0.99$ and $\delta=0$. The results show a pronounced change in the temporal behavior as the coupling strength increases. For the weaker coupling strengths, $\Omega_0=0.15\eta,\eta,$ and $2\eta$, the trace distance exhibits relatively slow variations and distinct revival structures. In particular, the distinguishability can remain appreciable over extended time intervals before undergoing a substantial decrease. The corresponding $\sigma_B(t)$ curves contain relatively separated positive and negative contributions, reflecting the comparatively slow evolution of the interference between the collective amplitudes. For stronger coupling strengths, $\Omega_0=3\eta,4\eta,$ and $5\eta$, the trace distance develops more rapid and pronounced oscillations, accompanied by repeated sign changes in $\sigma_B(t)$. These features indicate successive episodes of distinguishability loss and recovery. The stronger atom–surface-plasmon interaction modifies the characteristic dynamical timescales of the symmetric and antisymmetric modes, leading to more rapid evolution of their relative phase and hence more frequent changes in the interference term governing $D_B(t)$. The effect is particularly significant at $U(x_{21},z_0)=0.99$, where the symmetric and antisymmetric modes have very different coupling strengths. The antisymmetric mode is weakly coupled to the reservoir, whereas the symmetric mode remains more strongly coupled. Consequently, the battery distinguishability is strongly influenced by the evolution of the symmetric amplitude relative to the slowly varying antisymmetric amplitude. The results demonstrate that increasing $\Omega_0$ changes not only the timescale of the battery dynamics but also the frequency and temporal distribution of the information-backflow intervals.
	
	\begin{figure}[H]
		\centering
		\includegraphics[width= 1\linewidth]{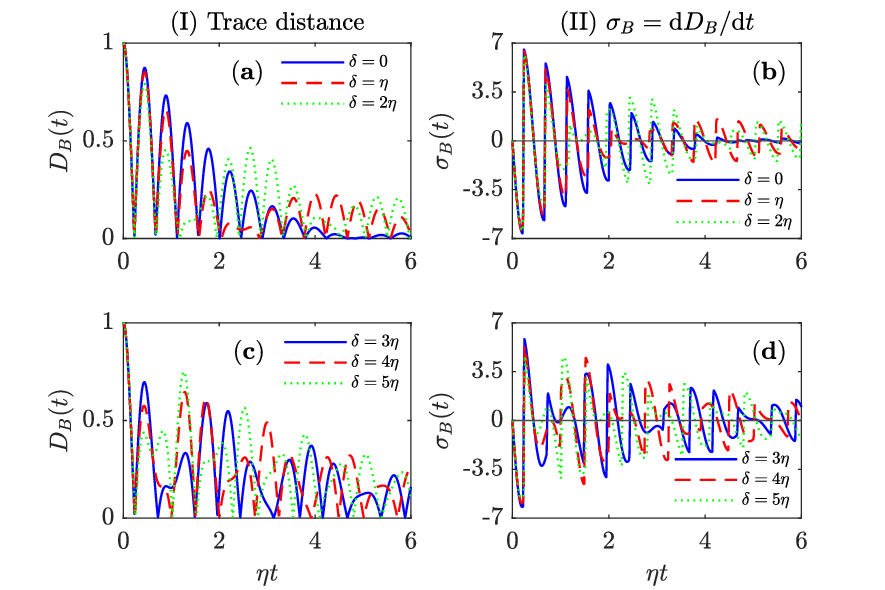}
		\caption{Time evolution of the trace distance $D_{B}$ and its time derivative $\sigma_{B}$ for the initial-state pair $ |eg\rangle $ and $|ge\rangle $  for different values of detuning, $\delta$. Here, $\Omega_0 = 5\eta$ and $U\left(x_{21},z_0\right) = 0.99$.}
		\label{fig8}
	\end{figure}
	Figure~\ref{fig8} examines the dependence of the battery trace distance $D_B(t)$ and its time derivative $\sigma_B(t)$ on the detuning $\delta$, with $\Omega_0=5\eta$ and $U(x_{21},z_0)=0.99$. The results show that detuning has a substantial influence on the temporal pattern of battery-level distinguishability. For the smaller detunings, $\delta=0,\eta,$ and $2\eta$, the trace distance initially exhibits pronounced oscillations followed by a reduction in their amplitude. The detailed revival pattern, however, changes with detuning. In particular, the distinguishability associated with $\delta=\eta$ and $2\eta$ displays revivals at different times from those observed at resonance. The corresponding time derivatives show that detuning modifies both the magnitude and the temporal distribution of the positive intervals, and hence the periods during which information becomes more accessible through the battery. For the larger detunings, $\delta=3\eta,4\eta,$ and $5\eta$, the trace distance exhibits a more irregular oscillatory pattern, with appreciable revivals persisting over the displayed time interval. The associated $\sigma_B(t)$ curves likewise show repeated positive and negative intervals. This behavior reflects the influence of detuning on the effective spectral overlap between the atomic transition and the structured surface-plasmon reservoir. By changing the relative phase evolution and the temporal behavior of the collective amplitudes, detuning modifies the interference responsible for the battery trace distance, $ D_B(t)=\left|\operatorname{Re}[G_s(t)G_a^*(t)]\right|$. Consequently, the detuning controls the timing and strength of the distinguishability revivals and provides an additional means of modifying the information backflow accessible to the battery.

	\begin{figure}[H]
		\centering
		\includegraphics[width= 1\linewidth]{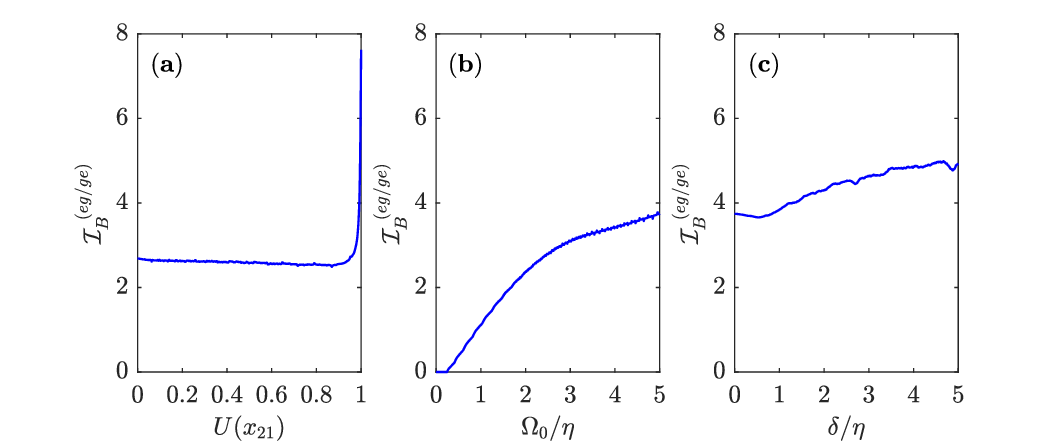}
		\caption{The accumulated battery-accessible information backflow, $\mathcal{I}_B^{(eg/ge)}$, associated with the specified pair of initial two-qubit states $ |eg\rangle $ and $|ge\rangle $ versus (a) $U(x_{21}, z_0)$, (b) $\Omega_0/\eta$ and (c) $\delta/\eta$. Other parameters are the same as in Fig.~\ref{fig2}.}
		\label{fig9}
	\end{figure}
	While Figs.~\ref{fig6}, \ref{fig7}, and~\ref{fig8} illustrate the time-dependent recovery of distinguishability, it is also useful to quantify the total accumulated information backflow over the evolution interval. Figure~\ref{fig9} presents the accumulated battery-accessible information backflow, $\mathcal I_B^{(eg/ge)}$, as a function of the interatomic coupling parameter $U(x_{21},z_0)$, the atom–surface-plasmon coupling strength $\Omega_0/\eta$, and the detuning $\delta/\eta$. In contrast to the time-dependent quantities displayed in Figs.~\ref{fig6}, \ref{fig7}, and~\ref{fig8}, this measure accounts for the total positive variation of the battery trace distance over the considered evolution interval. It therefore quantifies the accumulated recovery of distinguishability accessible to the battery for the selected initial-state pair $(|eg\rangle,|ge\rangle)$. Figure~\ref{fig9}(a) shows that $\mathcal I_B^{(eg/ge)}$ remains comparatively weakly dependent on $U(x_{21},z_0)$ over most of the investigated range, followed by a sharp increase as $U(x_{21},z_0)$ approaches unity. This enhancement is associated with the increasingly unequal coupling strengths of the symmetric and antisymmetric collective modes. In this regime, the antisymmetric channel becomes progressively decoupled from the reservoir, while the symmetric channel remains coupled. The resulting difference in their dynamical evolution strongly modifies the interference term that determines the battery trace distance. Near $U=1$, this produces a substantial increase in the total positive variation of $D_B(t)$, and hence in the accumulated battery-accessible information backflow. Figure~\ref{fig9}(b) demonstrates a monotonic increase in the accumulated backflow with increasing $\Omega_0/\eta$ over the investigated range. A stronger atom–surface-plasmon interaction modifies the collective-mode evolution and produces more pronounced temporal variations in their interference. As a result, the battery trace distance undergoes a greater total positive variation during the evolution. This trend is consistent with the increasingly rapid oscillatory behavior observed in Fig.~\ref{fig7}. Finally, Fig.~\ref{fig9}(c) shows a gradual increase in $\mathcal I_B^{(eg/ge)}$ with detuning. Although detuning changes the timing and detailed structure of the distinguishability revivals, as demonstrated in Fig.~\ref{fig8}, the integrated positive variation increases over the parameter range considered. This indicates that the accumulated backflow depends not only on the peak magnitude of individual revivals but also on their number, duration, and temporal distribution.
	
	Taken together, these results show that the interatomic coupling, atom–surface-plasmon coupling, and detuning provide distinct means of controlling the accumulated information backflow accessible to the battery. The comparison with Figs.~\ref{fig6}, \ref{fig7}, and~\ref{fig8} also highlights why the time-dependent trace distance and its derivative must be considered alongside the integrated measure: different temporal patterns can lead to similar accumulated backflow, while relatively modest changes in the instantaneous dynamics can produce substantial differences in the total positive variation.
	
	The quantity $\mathcal{I}_B^{(eg/ge)}$ characterizes the non-Markovian behavior accessible at the battery level through the recovery of distinguishability between the two selected initial preparations, $|eg\rangle$ and $|ge\rangle$. Its positive contributions arise whenever the battery trace distance increases, indicating that information about the initial global preparation becomes more accessible through measurements on the battery. It is important, however, to distinguish this pair-specific characterization from an independently optimized BLP measure of the battery alone. Since the two selected preparations differ in the initial states of both the charger and the battery, the present calculation does not correspond to optimizing the battery trace distance under a common charger preparation. Thus, $\mathcal{I}_B^{(eg/ge)}$ quantifies battery-accessible information backflow for the specified charger–battery preparations, providing a local characterization of non-Markovian behavior without requiring an independent battery-only dynamical map.
	
	Having characterized the information backflow at both the two-atom and battery levels, we now examine how the structured-reservoir dynamics influence the actual charging performance of the battery.
	
	\section{Quantum-Battery Performance: Energy, Power, and Extractable Work}\label{sec4}
	A quantum battery (QB) is a quantum system whose internal degrees of freedom are used to store and subsequently release energy. Its performance cannot be characterized solely by the amount of energy accumulated during charging, since the energy stored in a quantum state is not necessarily fully extractable as useful work. In the present model, atom (B) acts as the battery, while atom (A) serves as the charger. We characterize the battery performance through three complementary quantities: stored energy, average charging power, and ergotropy.
	Let $\rho_B\left(t\right)$ denote the reduced density operator of the battery and  $\hat{\mathcal{H}}_B$ its free Hamiltonian. The energy stored in the battery relative to its initial state is defined as
	\begin{equation}
		\label{eq38}
		\Delta \mathcal{E}_B(t) = \text{Tr}\left[\hat{\mathcal{H}}_B \hat{\rho}_B(t)\right] - \text{Tr}\left[\hat{\mathcal{H}}_B \hat{\rho}_B(0)\right],
	\end{equation}
	Since the battery is initially prepared in its ground state, the initial excitation is supplied by the charger atom. The average charging power up to time $t$ is therefore defined as 
	
	\begin{equation}
		\label{eq39}
		\mathcal{P}_B(t) = \frac{\Delta \mathcal{E}_B(t)}{t}.
	\end{equation}
	This quantity measures the average rate at which energy has been accumulated over the charging interval $[0,t]$. It should be distinguished from the instantaneous energy-transfer rate, $d\Delta \mathcal{E}_B(t)/dt$. In particular, a large stored energy does not necessarily correspond to a large average charging power, since the latter also depends on the time required to accumulate that energy.
	
	The stored energy alone does not determine how much useful work can be extracted from the battery. To quantify the extractable work, we use the concept of ergotropy. For a battery state $\rho_B$, the ergotropy is defined as the maximum work extractable through a cyclic unitary transformation \cite{Allahverdyan2004Ergotropy}:
	\begin{equation}
		\label{eq40}
		\mathcal{W} = \text{Tr} \left[\hat{\mathcal{H}}_B \hat{\rho}_B\right] - \min_{\hat{U}} \text{Tr} \left[\hat{\mathcal{H}}_B \hat{U} \hat{\rho}_B \hat{U}^\dagger\right],
	\end{equation}
	where the minimization is taken over unitary transformations acting on the battery. The state that minimizes the energy is called the passive state, denoted by $\hat{\Pi}_{\rho_B}$. Thus,
	
	\begin{equation}
		\label{eq41}
		\mathcal{W} = \text{Tr} \left[\hat{\mathcal{H}}_B \hat{\rho}_B\right] - \text{Tr} \left[\hat{\mathcal{H}}_B \hat{\Pi}_{\rho_B}\right].
	\end{equation}
	
	A passive state is a state from which no work can be extracted by a cyclic unitary operation \cite{Allahverdyan2004Ergotropy}. The ergotropy consequently measures the part of the battery's mean energy that is available for work extraction under this idealized protocol.
	
	For completeness, consider the spectral decompositions
	\begin{equation}
		\begin{split}
			\label{eq42}
			\hat{\mathcal{H}}_B & = \sum_{i} \varepsilon_i \ketbra{\varepsilon_i}{\varepsilon_i}, \quad \varepsilon_1 \leq \varepsilon_2 \leq \cdots \leq \varepsilon_i, \\
			\hat{\rho}_B & = \sum_{j} \varphi_j \ketbra{\varphi_j}{\varphi_j}, \quad \varphi_1 \geq \varphi_2 \geq \cdots \geq \varphi_j.
		\end{split}
	\end{equation}
	
	The passive state is obtained by assigning the largest eigenvalue of $\rho_B$ to the lowest-energy eigenstate of $\hat{\mathcal{H}}_B$, the second-largest eigenvalue to the second-lowest-energy eigenstate, and so on \cite{Allahverdyan2004Ergotropy}:
	\begin{equation}
		\label{eq43}
		\hat{\Pi}_{\rho_B} = \hat{U} \hat{\rho}_B \hat{U}^\dagger = \sum_{i} \varphi_i \ketbra{\varepsilon_i}{\varepsilon_i}.
	\end{equation}

	The ergotropy can equivalently be written as \cite{Allahverdyan2004Ergotropy}
	\begin{equation}\label{eq44}
		\mathcal{W} = \sum_{i,j} \varphi_j \varepsilon_i \left(\abs{\braket{\varphi_j}{\varepsilon_i}}^2 - \delta_{i,j}\right),
	\end{equation}
	where $\delta_{i,j}$ is the Kronecker delta.
	For the present two-level battery, the single-excitation dynamics yields a reduced state that is diagonal in the energy basis \cite{Tabesh2020Environment},
	\begin{equation}
		\label{eq45}
		\rho_B(t)=
		\left[1-|C_2(t)|^2\right]|g_B\rangle\langle g_B|
		+|C_2(t)|^2|e_B\rangle\langle e_B|.
	\end{equation}
	
	Taking the ground-state energy as the reference, the stored energy and ergotropy therefore reduce to
	\begin{align}
		\begin{split}
			\label{eq46}
			&\Delta \mathcal{E}_B(t) = \hbar\omega_0 \abs{C_2\left(t\right)}^2,\\
			&\mathcal{W} = \hbar\omega_0 \max\left[0, 2\abs{C_2\left(t\right)}^2-1\right].
		\end{split}
	\end{align}
	These expressions highlight an important distinction between energy storage and work extraction. For the present two-level battery, the ergotropy vanishes whenever the excited-state population does not exceed one half, since the battery state is then passive and no work can be extracted through a cyclic unitary transformation. A nonzero stored energy therefore does not necessarily imply the availability of extractable work; the latter requires population inversion. In the following numerical results, we set $\mathcal{W}_0 =\hbar\omega_0=1$, so energies and ergotropy are expressed in units of the atomic transition energy. In the rest of this section, we analyze the charging dynamics of the QB.
	
	\subsection{Effect of the interatomic interaction strength}\label{sec4.1}
\begin{figure}[ht]
		\centering
		\includegraphics[width= 1\linewidth]{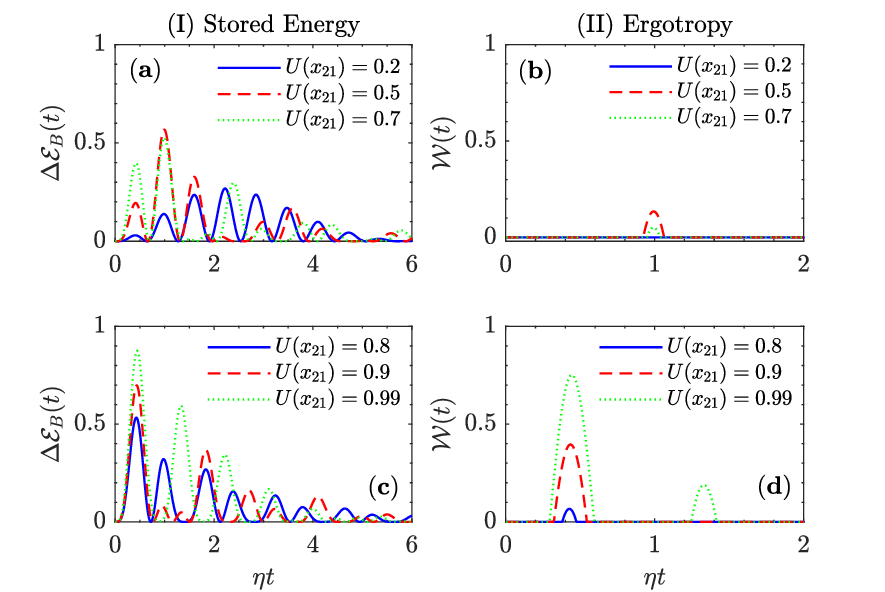}
		\caption{Stored energy ((a) and (b)) and ergotropy ((c) and (d)) of the QB as a function of scaled time $\eta t$ for different values of interaction strength between atoms, i.e. $U\left(x_{21},z_0\right)$. Here, $\delta = 0$ and $\Omega_0 = 5\eta$.}
		\label{fig10}
	\end{figure}

	Figure~\ref{fig10} shows the time evolution of the stored energy, $\Delta \mathcal{E}_B(t)$, and the ergotropy, $\mathcal W(t)$, for different values of the interatomic interaction parameter $U(x_{21},z_0)$, with $\delta=0$ and $\Omega_0=5\eta$. The stored energy exhibits damped oscillations, indicating repeated energy exchange between the charger and the battery. As $U$ increases, the oscillatory behavior becomes more pronounced, although the peak stored energy does not increase monotonically over the entire parameter range. In particular, for intermediate values, $0.5\leq U\leq0.8$, the oscillations become more visible while their peak amplitudes can decrease. This behavior is closely related to the different responses of the symmetric and antisymmetric collective modes. Since their effective couplings are $\kappa_s=\Omega_0\sqrt{1+U}$ and $\kappa_a=\Omega_0\sqrt{1-U}$, increasing $U$ enhances the coupling of the symmetric mode while suppressing that of the antisymmetric mode. The resulting difference in their dynamical timescales modifies the interference between $G_s(t)$ and $G_a(t)$, which determines the battery excitation probability, $ P_B(t)=\frac14|G_s(t)-G_a(t)|^2 $. Consequently, the energy oscillations and their revivals reflect the combined evolution of the two collective modes rather than the behavior of either mode independently. The ergotropy displayed in Figs.~\ref{fig10}(b) and~\ref{fig10}(d) further distinguishes energy storage from useful work extraction. For $U=0.2$, the battery does not reach population inversion in the plotted interval, and its ergotropy remains zero. For larger interaction strengths, the battery reaches population inversion during certain time intervals, giving rise to nonzero ergotropy. The magnitude and timing of these intervals depend on $U$, with pronounced extractable-work peaks appearing for the larger interaction strengths. Thus, the interaction parameter controls not only the energy transferred to the battery but also whether, and when, that energy becomes available for work extraction. These observations are consistent with the battery-accessible information backflow discussed in Sec. 3.3. In particular, the measure $\mathcal I_B^{(eg/ge)}$ in Fig. ~\ref{fig9} increases sharply as $U(x_{21},z_0)$ approaches unity. This regime is also characterized by a strongly suppressed antisymmetric-mode coupling and a substantial difference between the collective-mode timescales. Nevertheless, the increase in information backflow should not be interpreted as a direct measure of the stored energy or ergotropy, since these quantities also depend on the individual mode populations and on the population-inversion condition.

	\begin{figure}[H]
		\centering
		\includegraphics[width= 0.5\linewidth]{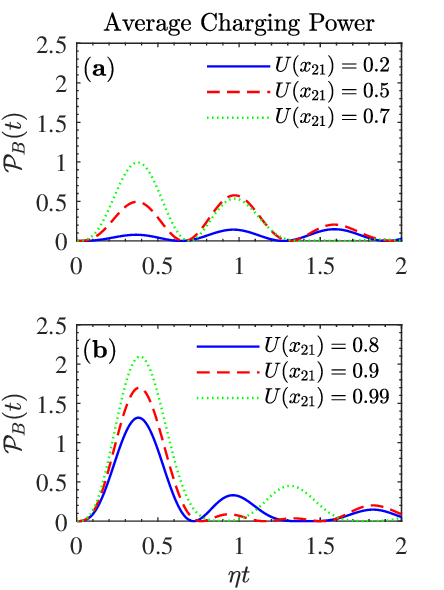}
		\caption{Average charging power of the QB versus scaled time $\eta t$ for different values of interaction strength between atoms, i.e. $U\left(x_{21},z_0\right)$. All other parameters are the same as in Fig.~\ref{fig10}.}
		\label{fig11}
	\end{figure}
	Figure~\ref{fig11} presents the corresponding average charging power for the same values of $U$. The power exhibits pronounced peaks, reflecting periods during which a relatively large amount of energy has accumulated over a short charging interval. Its peak magnitude and position change with the interatomic interaction. In general, the larger interaction strengths produce more pronounced power peaks than the weaker-interaction cases, although the dependence is not strictly monotonic across all the plotted values. This behavior follows from the interaction-dependent energy-transfer dynamics and the different timescales of the collective modes. The comparison with Fig.~\ref{fig10} also shows that the parameter value that produces a large stored-energy peak does not necessarily maximize the average charging power at the same time.

	\subsection{Effect of the coupling strength to the surface-plasmon field}\label{sec4.2}
\begin{figure}[H]
		\centering
		\includegraphics[width= 1\linewidth]{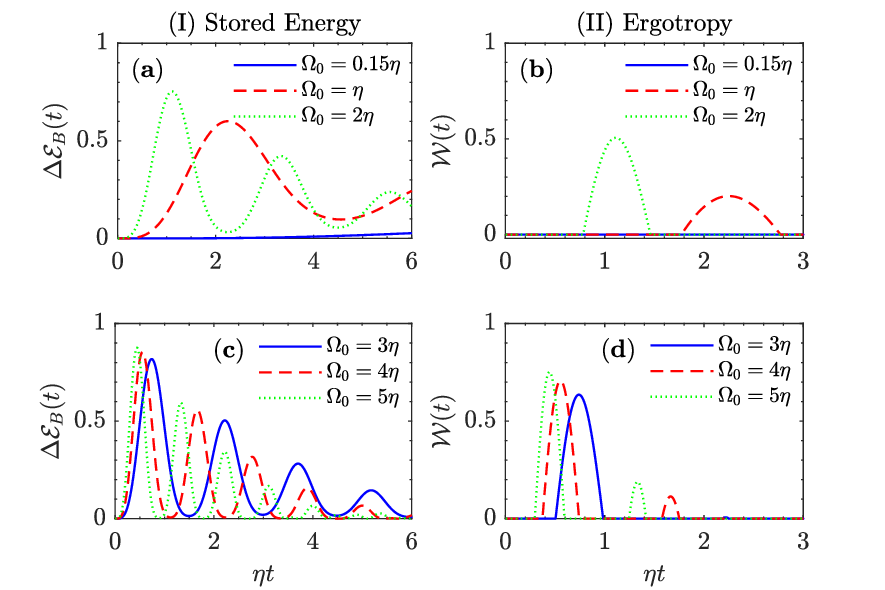}
		\caption{Stored energy [(a) and (b)] and ergotropy [(c) and (d)] of the QB as a function of scaled time $\eta t$ for different values of coupling strength to the SP field, i.e. $\Omega_0$. Here, $\delta = 0$ and $U\left(x_{21},z_0\right) = 0.99$.}
		\label{fig12}
	\end{figure}

\begin{figure}[H]
		\centering
		\includegraphics[width= 0.5\linewidth]{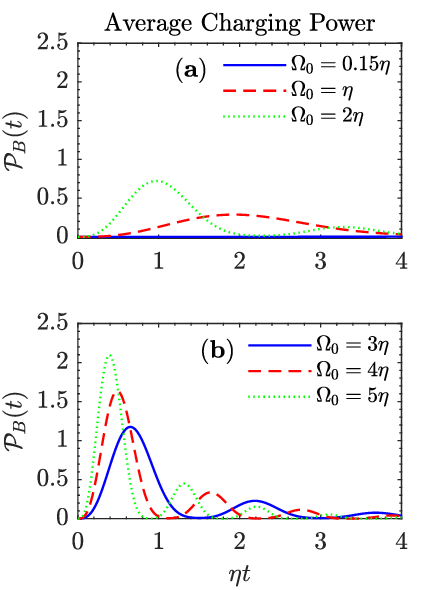}
		\caption{Average charging power of the QB as a function of scaled time $\eta t$ for different values of coupling strength to the SP field, i.e. $\Omega_0$. All other parameters are the same as in Fig.~\ref{fig12}.}
		\label{fig13}
	\end{figure}

	The influence of the coupling strength $\Omega_0$ on the battery performance is investigated in Figs.~\ref{fig12} and~\ref{fig13}, with $U(x_{21},z_0)=0.99$ and $\delta=0$. Figure~\ref{fig12} shows the stored energy and ergotropy for different values of $\Omega_0$. For the weakest coupling, $\Omega_0=0.15\eta$, the stored energy exhibits an almost monotonic relaxation, without pronounced oscillations, and the ergotropy remains zero. This behavior is consistent with the Markovian regime identified in Sec. 3 for this parameter choice: the collective amplitudes decay without the pronounced revivals required for repeated energy exchange between the charger and the battery. For $\Omega_0=\eta$ and $2\eta$, oscillations develop in the stored energy, indicating the onset of repeated energy exchange. The oscillations decay more rapidly for the intermediate coupling than for the stronger one, while the ergotropy becomes nonzero when the battery reaches population inversion. This is consistent with the intermediate-backflow regime discussed in Sec. 3, in which the two collective channels need not exhibit the same dynamical character. For the larger coupling strengths, $\Omega_0=3\eta$, $4\eta$, and $5\eta$, the energy exhibits more rapid oscillations and repeated revivals. The corresponding ergotropy curves show several intervals of nonzero extractable work, demonstrating that the battery can repeatedly enter the active regime during its evolution.
	
	The physical origin of these changes is the modification of the collective-mode dynamics by the coupling to the structured surface-plasmon field. Increasing $\Omega_0$ changes both $\kappa_s$ and $\kappa_a$, thereby modifying the characteristic timescales and the relative evolution of $G_s(t)$ and $G_a(t)$. At sufficiently strong coupling, the memory effects of the structured reservoir become more pronounced, delaying the decay of the oscillations and allowing repeated energy exchange. This interpretation is consistent with the increase in battery-accessible information backflow with $\Omega_{0}$ found in Sec.\ref{sec3.3}. In the parameter range considered here, stronger coupling produces more pronounced oscillations in both the battery trace distance and the charging dynamics. However, the resulting changes in stored energy, ergotropy, and average charging power remain distinct, since these quantities depend on different features of the battery dynamics.
	
	Figure~\ref{fig13} shows the average charging power for the same coupling strengths. For $\Omega_0=0.15\eta$, the average power is nearly zero, reflecting the weak energy accumulation in the Markovian regime. As $\Omega_0$ increases, the power peaks become more pronounced, and their positions shift toward earlier times for the larger coupling strengths. This behavior indicates that stronger coupling can accelerate energy transfer to the battery over the parameter range considered. The power curves therefore complement the stored-energy and ergotropy results in Fig.~\ref{fig12}: the coupling strength affects not only the amount of energy accumulated and its extractable fraction but also the timescale over which charging takes place.

	\subsection{Effect of detuning}\label{sec4.3}
	\begin{figure}[H]
		\centering
		\includegraphics[width= 1\linewidth]{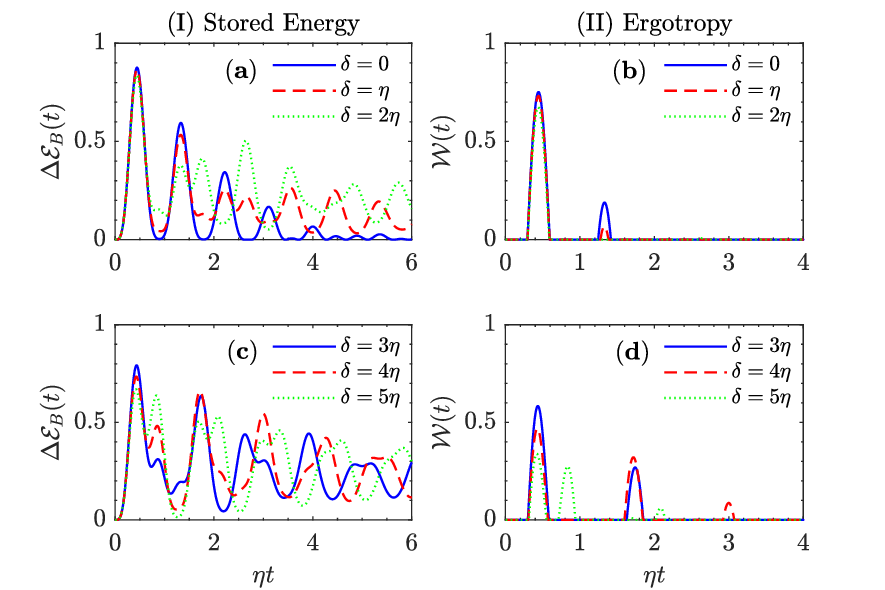}
		\caption{Stored energy [(a) and (b)] and ergotropy [(c) and (d)] of the QB as a function of scaled time $\eta t$ for different values of detuning $\delta$. Here, $\Omega_0 = 5\eta$ and $U\left(x_{21},z_0\right) = 0.99$.}
		\label{fig14}
	\end{figure}
	
	\begin{figure}[H]
		\centering
		\includegraphics[width= 0.5\linewidth]{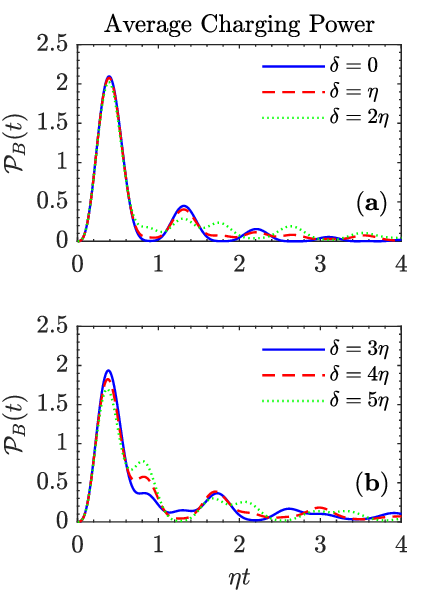}
		\caption{Average charging power of the QB as a function of scaled time $\eta t$ for different values of detuning $\delta$. Here, $\Omega_0=5\eta$ and $U(x_{21},z_0)=0.99$.}
		\label{fig15}
	\end{figure}

	Figures~\ref{fig14} and~\ref{fig15} illustrate the effect of detuning \(\delta\) on the quantum-battery performance for \(\Omega_0=5\eta\) and \(U(x_{21},z_0)=0.99\). Figure~\ref{fig14} shows the stored energy and ergotropy, while Fig.~\ref{fig15} presents the corresponding average charging power. As shown in Figs.~\ref{fig14}(a) and~\ref{fig14}(b), for $\delta=0,\eta,$ and $2\eta$, the stored energy exhibits pronounced initial oscillations, followed by a reduction in their amplitude. At larger detunings, $\delta=3\eta,4\eta,$ and $5\eta$, appreciable energy oscillations and revivals persist over a longer time interval [Figs.~\ref{fig14}(c) and~\ref{fig14}(d)]. This behavior reflects the influence of detuning on the relative evolution and interference of the symmetric and antisymmetric collective modes, since the battery excitation probability is given by $P_B(t)=\frac{1}{4}|G_s(t)-G_a(t)|^2$. The ergotropy curves reveal that stored energy is not necessarily extractable as useful work. Nonzero ergotropy occurs only when the battery reaches population inversion. While the smaller detunings mainly produce ergotropy during the initial charging stage, larger detunings give rise to additional intervals of extractable work at later times. Thus, the persistence of energy oscillations does not imply continuous availability of useful work.
	
	The average charging power in Fig.~\ref{fig15} exhibits a different dependence on detuning. For $\delta=0,\eta,$ and $2\eta$, a pronounced initial peak is followed by a rapid reduction and smaller subsequent peaks; notably, the initial peak decreases as detuning increases within this range [Fig.~\ref{fig15}(a)]. For larger detunings [Fig.~\ref{fig15}(b)], the initial peak is again followed by weaker oscillatory contributions. Hence, longer-lasting energy oscillations do not necessarily lead to a larger initial average charging power. These observations can be related to the battery-accessible information backflow discussed in Sec.\ref{sec3.3}. The detuning-dependent trace-distance revivals and the persistence of energy oscillations both reflect changes in the collective-mode dynamics. Nevertheless, they need not exhibit identical behavior: the information-backflow measure characterizes the recovery of distinguishability for the selected initial pair $(|eg\rangle,|ge\rangle)$, whereas the battery performance is evaluated for the charging preparation $|e_Ag_B\rangle$. Moreover, ergotropy requires population inversion, a condition not captured by the trace-distance measure.
	
	Overall, detuning controls the temporal pattern of energy transfer and the intervals in which stored energy becomes extractable. Its effects on energy storage, average charging power, and ergotropy are distinct; therefore, stronger or more persistent non-Markovian dynamics do not necessarily optimize all aspects of battery performance simultaneously.

\begin{figure}[H]
		\centering
		\includegraphics[width = \linewidth]{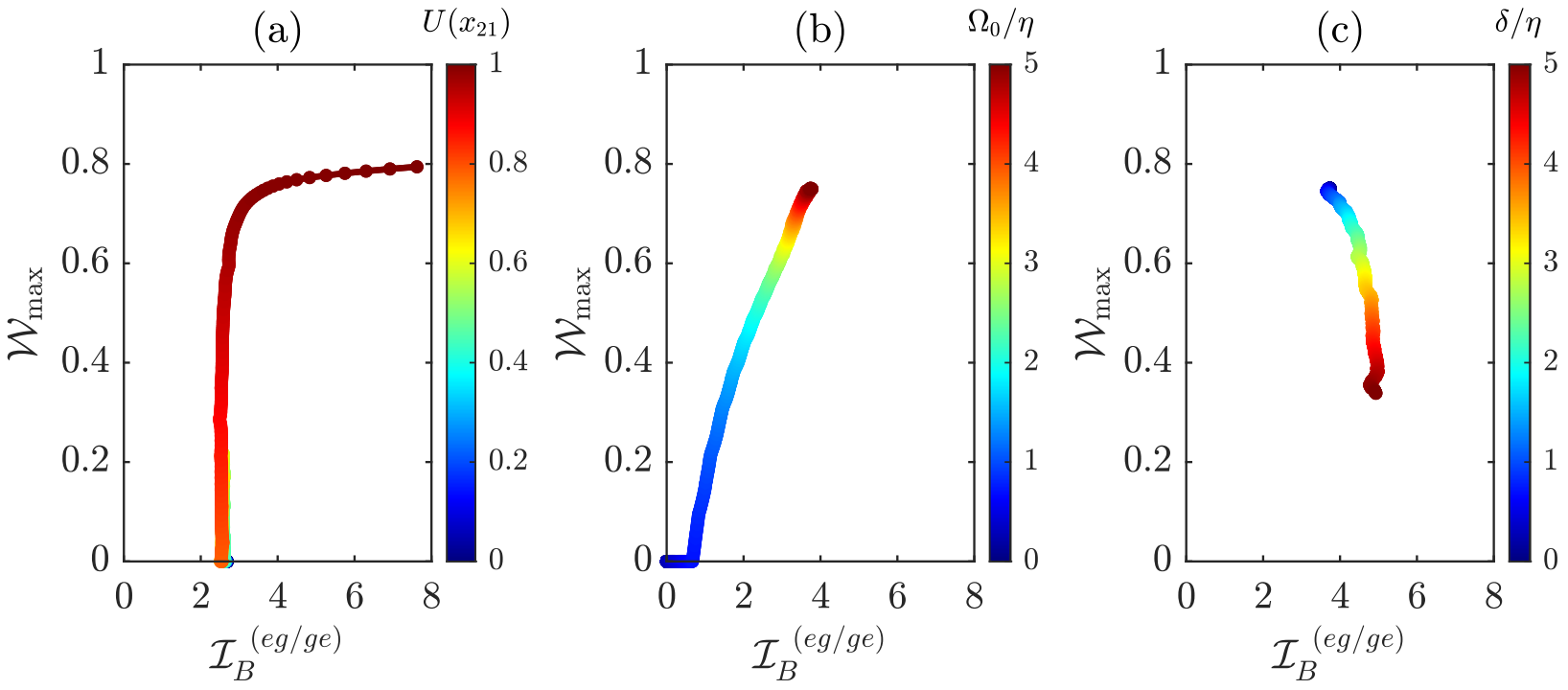}
		\caption{Maximum ergotropy ($\mathcal W_{max}$) as a function of the accumulated battery-accessible information backflow ($\mathcal I_B^{(eg/ge)}$), for different values of (a) $U(x_{21},z_0)$, (b) $\Omega_0/\eta$, and (c) $\delta/\eta$. Here, $\mathcal W_{\max}=\max_{0 \leq t\leq T} \mathcal W(t)$ denotes the maximum ergotropy attained over the time interval $[0,T]$ for each parameter value. The accumulated information backflow is evaluated over the same time interval. All other parameters are the same as in Fig.~\ref{fig2}.}
		\label{fig16}
	\end{figure}

	The preceding results indicate that information backflow and battery performance are related through their common dependence on the collective-mode dynamics. In particular, both the battery excitation probability, $P_B(t)=|G_s(t)-G_a(t)|^2/4$, and the battery trace distance, $D_B(t)=|\operatorname{Re}[G_s(t)G_a^*(t)]|$, depend on the collective-mode amplitudes and their interference. Nevertheless, they quantify different physical properties: the former determines the energy stored in the battery, whereas the latter characterizes the recovery of distinguishability for the selected initial-state pair. To examine how these quantities are related over the parameter ranges considered, we compare the maximum ergotropy with the accumulated battery-accessible information backflow in Fig.~\ref{fig16}.

	Figure~\ref{fig16} provides a complementary perspective on the relationship between battery performance and information backflow by examining the maximum ergotropy as a function of the accumulated battery-accessible information backflow. As shown in Figs.~\ref{fig16}(a) and~\ref{fig16}(b), increasing $U(x_{21},z_0)$ and $\Omega_0/\eta$ leads to an increase in both $\mathcal I_B^{(eg/ge)}$ and $\mathcal W_{max}$, revealing a positive association between these quantities for the parameter ranges considered. However, this behavior is not universal. In Fig.~\ref{fig16}(c), increasing the detuning substantially reduces the maximum ergotropy, while the accumulated information backflow varies only weakly. This contrast demonstrates that, although information backflow can accompany enhanced battery performance under certain conditions, it does not uniquely determine the maximum extractable work. The dependence of ergotropy on the system parameters also reflects their influence on the population dynamics and the occurrence of population inversion in the battery. Therefore, the results establish a parameter-dependent association between information backflow and battery performance rather than a direct causal relationship.

	\section{Conclusion}\label{sec5}
	In this work, we have investigated the non-Markovian dynamics and charging performance of a two-atom quantum battery embedded in a zero-index metamaterial environment. By exploiting the symmetric and antisymmetric collective modes of the two-atom system, we have examined how the structured reservoir affects information backflow and energy transfer, and how these effects are reflected in the energetic properties of the battery.
	
	We first quantified the non-Markovian dynamics of the two-atom system using the Breuer–Laine–Piilo (BLP) measure. By considering orthogonal pure-state pairs within the single-excitation subspace, we derived an analytical expression for the trace distance in terms of a single parameter $x$ that characterizes the initial-state pair. This reduction converts the optimization of the BLP measure into a one-dimensional numerical maximization over $x$. We then compared the optimized measure with that obtained from the symmetric–antisymmetric collective-state pair. The results show that the choice of initial states can substantially affect the quantified information backflow, particularly when the symmetric and antisymmetric coupling strengths become markedly different. We also examined information backflow at the battery level through the trace distance between the reduced battery states associated with the initial-state pair $(|eg\rangle,|ge\rangle)$. This provides a pair-specific characterization of battery-accessible information backflow, distinct from both the optimized BLP measure of the two-atom system and an independently optimized BLP measure of the battery dynamics.
	
	A further distinction concerns the interpretation of information revivals in terms of genuine information backflow. In the present model, the electromagnetic environment is initially in its pure vacuum state and is uncorrelated with the two-atom system. Since the joint atom–field evolution is unitary, the results of Buscemi et al. \cite{Buscemi2025} imply that trace-distance revivals of the complete two-atom system cannot be attributed to noncausal revivals arising from an inert environmental extension. Thus, the information backflow identified by the BLP analysis of the joint two-atom system has a genuine interpretation within the framework considered in Ref. \cite{Buscemi2025}. This conclusion should be distinguished from the battery-accessible quantity $\mathcal I_B^{(eg/ge)}$, which characterizes distinguishability recovery for a specific pair of global preparations with different initial charger states and does not, by itself, establish genuine information transfer into the battery alone. A complementary approach to characterizing the genuinely quantum contribution to non-Markovianity is provided by squashed quantum non-Markovianity \cite{Gangwar2025}, although this measure is not evaluated in the present work.
	
	We next investigated the battery performance through its stored energy, average charging power, and ergotropy. By varying the interatomic interaction parameter, the surface-plasmon coupling strength, and the detuning, we showed that the reservoir parameters can substantially modify the temporal evolution of energy transfer, including the amplitude and persistence of energy oscillations and revivals. The resulting changes in the population dynamics do not affect all battery performance measures in the same way. In particular, persistent energy oscillations do not necessarily lead to enhanced average charging power or greater extractable work. Since the reduced battery state is diagonal in the energy eigenbasis, nonzero ergotropy arises only when the battery population becomes inverted. Thus, stored energy and extractable work provide distinct assessments of the charging process.
	
	Finally, we investigated the relationship between the accumulated battery-accessible information backflow and the maximum ergotropy attained during the evolution. The results reveal that these quantities can increase together for certain parameter variations, whereas their trends differ for others. This behavior demonstrates that information backflow is not, by itself, a universal indicator of improved battery performance. Although the battery excitation probability and the battery trace distance are both governed by the collective-mode amplitudes and their interference, they characterize different aspects of the dynamics: energy storage and the recovery of state distinguishability, respectively. Their relationship is therefore dependent on the system parameters and on the resulting population dynamics.
	
	Our results establish that the structured reservoir governs both the information dynamics and the energetic response of the two-atom quantum battery. However, an increase in information backflow does not necessarily lead to improved charging performance or greater extractable work. The relationship between these quantities depends on the system parameters and on how the resulting collective dynamics affects the battery population. A consistent assessment of non-Markovian effects in quantum-battery operation therefore requires distinguishing the optimized information backflow of the two-atom system from the pair-specific information backflow accessible at the battery level, and examining both separately from the energetic quantities that characterize energy storage and work extraction.
	
	\bibliographystyle{IEEEtran}
	\bibliography{ref}

@article{Dowling2003Technology,
  author  = {J.~P.~Dowling and G.~J.~Milburn},
  title   = {Quantum technology: the second quantum revolution},
  journal = {Philos. Trans. R. Soc. A},
  year    = {2003},
  volume  = {361},
  pages   = {1655--1674},
  doi     = {10.1098/rsta.2003.1227}
}

@article{Acin2018Roadmap,
  author  = {A.~Ac\'in and others},
  title   = {The quantum technologies roadmap: a European community view},
  journal = {New J. Phys.},
  year    = {2018},
  volume  = {20},
  pages   = {080201},
  doi     = {10.1088/1367-2630/aad1ea}
}

@article{Alicki2013Work,
  author  = {R.~Alicki and M.~Fannes},
  title   = {Entanglement boost for extractable work from ensembles of quantum batteries},
  journal = {Phys. Rev. E},
  year    = {2013},
  volume  = {87},
  pages   = {042123},
  doi     = {10.1103/PhysRevE.87.042123}
}

@article{Hadipour2025Amplified,
	author  = {Hadipour, Maryam and Nikdel Yousefi, Negar and
	Mortezapour, Ali and Sharifi Miavaghi, Amir and Haseli, Soroush},
	title   = {Amplified quantum battery via dynamical modulation},
	journal = {Scientific Reports},
	volume  = {15},
	pages   = {14578},
	year    = {2025},
	doi     = {10.1038/s41598-025-99291-3}
}

@article{Binder2015Quantacell,
  author  = {F.~C.~Binder and S.~Vinjanampathy and K.~Modi and J.~Goold},
  title   = {Quantacell: powerful charging of quantum batteries},
  journal = {New J. Phys.},
  year    = {2015},
  volume  = {17},
  pages   = {075015},
  doi     = {10.1088/1367-2630/17/7/075015}
}

@article{Andolina2019ManyBody,
  author  = {G.~M.~Andolina and M.~Keck and A.~Mari and V.~Giovannetti and M.~Polini},
  title   = {Quantum versus classical many-body batteries},
  journal = {Phys. Rev. B},
  year    = {2019},
  volume  = {99},
  pages   = {205437},
  doi     = {10.1103/PhysRevB.99.205437}
}

@article{Downing2023Quadratic,
  author  = {C.~A.~Downing and M.~S.~Ukhtary},
  title   = {A quantum battery with quadratic driving},
  journal = {Commun. Phys.},
  year    = {2023},
  volume  = {6},
  pages   = {322},
  doi     = {10.1038/s42005-023-01439-y}
}

@article{Hadipour2023Moving,
  author  = {M.~Hadipour and S.~Haseli and H.~Dolatkhah and M.~Rashidi},
  title   = {Study the charging process of moving quantum batteries inside cavity},
  journal = {Sci. Rep.},
  year    = {2023},
  volume  = {13},
  pages   = {10672},
  doi     = {10.1038/s41598-023-37800-y}
}

@article{Quach2023Future,
  author  = {J.~Q.~Quach and G.~Cerullo and T.~Virgili},
  title   = {Quantum batteries: The future of energy storage?},
  journal = {Joule},
  year    = {2023},
  volume  = {7},
  pages   = {2195--2200},
  doi     = {10.1016/j.joule.2023.09.003}
}

@article{Guo2024Rosen,
  author  = {W.-X.~Guo and F.-M.~Yang and F.-Q.~Dou},
  title   = {Analytically solvable many-body {Rosen--Zener} quantum battery},
  journal = {Phys. Rev. A},
  year    = {2024},
  volume  = {109},
  pages   = {032201},
  doi     = {10.1103/PhysRevA.109.032201}
}

@article{Song2024Remote,
  author  = {W.-L.~Song and H.-B.~Liu and B.~Zhou and W.-L.~Yang and J.-H.~An},
  title   = {Remote charging and degradation suppression for the quantum battery},
  journal = {Phys. Rev. Lett.},
  year    = {2024},
  volume  = {132},
  pages   = {090401},
  doi     = {10.1103/PhysRevLett.132.090401}
}

@article{Campaioli2024Batteries,
  author  = {F.~Campaioli and S.~Gherardini and J.~Q.~Quach and M.~Polini and G.~M.~Andolina},
  title   = {Colloquium: Quantum batteries},
  journal = {Rev. Mod. Phys.},
  year    = {2024},
  volume  = {96},
  pages   = {031001},
  doi     = {10.1103/RevModPhys.96.031001}
}

@article{Camposeo2025Materials,
  author  = {A.~Camposeo and T.~Virgili and F.~Lombardi and G.~Cerullo and D.~Pisignano and M.~Polini},
  title   = {Quantum batteries: A materials science perspective},
  journal = {Adv. Mater.},
  year    = {2025},
  volume  = {37},
  pages   = {2415073},
  doi     = {10.1002/adma.202415073}
}

@article{Ferraro2026Opportunities,
  author  = {D.~Ferraro and others},
  title   = {Opportunities and challenges of quantum batteries},
  journal = {Nat. Rev. Phys.},
  year    = {2026},
  volume  = {8},
  pages   = {115--127},
  doi     = {10.1038/s42254-025-00906-5}
}

@article{Chiribella2021Gates,
  author  = {G.~Chiribella and Y.~Yang and R.~Renner},
  title   = {Fundamental energy requirement of reversible quantum operations},
  journal = {Phys. Rev. X},
  year    = {2021},
  volume  = {11},
  pages   = {021014},
  doi     = {10.1103/PhysRevX.11.021014}
}

@article{Kurman2026Computation,
  author  = {Y.~Kurman and K.~Hymas and A.~Fedorov and W.~J.~Munro and J.~Quach},
  title   = {Powering quantum computation with quantum batteries},
  journal = {Phys. Rev. X},
  year    = {2026},
  volume  = {16},
  pages   = {011016},
  doi     = {10.1103/l39v-jwwz}
}

@article{Allahverdyan2004Ergotropy,
  author  = {A.~E.~Allahverdyan and R.~Balian and Th.~M.~Nieuwenhuizen},
  title   = {Maximal work extraction from finite quantum systems},
  journal = {Europhys. Lett.},
  year    = {2004},
  volume  = {67},
  pages   = {565--571},
  doi     = {10.1209/epl/i2004-10101-2}
}

@article{Tavis1968,
  author  = {M.~Tavis and F.~W.~Cummings},
  title   = {Exact solution for an {$N$}-molecule---radiation-field Hamiltonian},
  journal = {Phys. Rev.},
  year    = {1968},
  volume  = {170},
  pages   = {379--384},
  doi     = {10.1103/PhysRev.170.379}
}

@article{Yang2024Tavis,
  author  = {H.-Y.~Yang and H.-L.~Shi and Q.-K.~Wan and K.~Zhang and X.-H.~Wang and W.-L.~Yang},
  title   = {Optimal energy storage in the {Tavis--Cummings} quantum battery},
  journal = {Phys. Rev. A},
  year    = {2024},
  volume  = {109},
  pages   = {012204},
  doi     = {10.1103/PhysRevA.109.012204}
}

@article{Quach2022Absorption,
  author  = {J.~Q.~Quach and others},
  title   = {Superabsorption in an organic microcavity: Toward a quantum battery},
  journal = {Sci. Adv.},
  year    = {2022},
  volume  = {8},
  pages   = {eabk3160},
  doi     = {10.1126/sciadv.abk3160}
}

@article{Hymas2026Power,
  author  = {K.~Hymas and others},
  title   = {Superextensive electrical power from a quantum battery},
  journal = {Light Sci. Appl.},
  year    = {2026},
  volume  = {15},
  pages   = {168},
  doi     = {10.1038/s41377-026-02240-6}
}

@article{Breuer2009BLP,
  author  = {H.-P.~Breuer and E.-M.~Laine and J.~Piilo},
  title   = {Measure for the degree of non-Markovian behavior of quantum processes in open systems},
  journal = {Phys. Rev. Lett.},
  year    = {2009},
  volume  = {103},
  pages   = {210401},
  doi     = {10.1103/PhysRevLett.103.210401}
}

@article{Breuer2016Memory,
  author  = {H.-P.~Breuer and E.-M.~Laine and J.~Piilo and B.~Vacchini},
  title   = {Colloquium: Non-Markovian dynamics in open quantum systems},
  journal = {Rev. Mod. Phys.},
  year    = {2016},
  volume  = {88},
  pages   = {021002},
  doi     = {10.1103/RevModPhys.88.021002}
}

@article{Wissmann2012Pairs,
  author  = {S.~Wi\ss mann and A.~Karlsson and E.-M.~Laine and J.~Piilo and H.-P.~Breuer},
  title   = {Optimal state pairs for non-Markovian quantum dynamics},
  journal = {Phys. Rev. A},
  year    = {2012},
  volume  = {86},
  pages   = {062108},
  doi     = {10.1103/PhysRevA.86.062108}
}

@article{Li2022Reservoirs,
  author  = {J.~L.~Li and H.~Z.~Shen and X.~X.~Yi},
  title   = {Quantum batteries in non-Markovian reservoirs},
  journal = {Opt. Lett.},
  year    = {2022},
  volume  = {47},
  pages   = {5614--5617},
  doi     = {10.1364/OL.471820}
}

@article{Wang2026Memory,
  author  = {Y.~Wang and J.~Jin},
  title   = {Early-stage memory effect on the dephasing charger-mediated quantum battery},
  journal = {Phys. Rev. A},
  year    = {2026},
  volume  = {114},
  pages   = {032407},
  doi     = {10.1103/21db-dxvt}
}

@article{Morrone2023Collisions,
  author  = {D.~Morrone and M.~A.~C.~Rossi and A.~Smirne and M.~G.~Genoni},
  title   = {Charging a quantum battery in a non-Markovian environment: a collisional model approach},
  journal = {Quantum Sci. Technol.},
  year    = {2023},
  volume  = {8},
  pages   = {035007},
  doi     = {10.1088/2058-9565/accca4}
}

@article{Helmi2026Detuning,
  author  = {M.~Helmi Barati Farimani and A.~Mortezapour},
  title   = {Detuning-controlled phase transition from passive to active regimes in non-Markovian quantum batteries},
  journal = {Adv. Quantum Technol.},
  year    = {2026},
  volume  = {9},
  pages   = {e70422},
  doi     = {10.1002/qute.70422}
}

@article{Barnes2003Plasmons,
  author  = {W.~L.~Barnes and A.~Dereux and T.~W.~Ebbesen},
  title   = {Surface plasmon subwavelength optics},
  journal = {Nature},
  year    = {2003},
  volume  = {424},
  pages   = {824--830},
  doi     = {10.1038/nature01937}
}

@article{Tame2013Plasmonics,
  author  = {M.~S.~Tame and others},
  title   = {Quantum plasmonics},
  journal = {Nat. Phys.},
  year    = {2013},
  volume  = {9},
  pages   = {329--340},
  doi     = {10.1038/nphys2615}
}

@article{Jiang2007Zero,
  author  = {H.-T.~Jiang and H.~Chen and S.-Y.~Zhu},
  title   = {Rabi splitting with excitons in effective (near) zero-index media},
  journal = {Opt. Lett.},
  year    = {2007},
  volume  = {32},
  pages   = {1980--1982},
  doi     = {10.1364/OL.32.001980}
}

@article{Fang2017Slabs,
  author  = {W.~Fang and G.-X.~Li and Y.~Yang and Z.~Ficek},
  title   = {Collective dynamics and entanglement of two distant atoms embedded into single-negative index material},
  journal = {Opt. Express},
  year    = {2017},
  volume  = {25},
  pages   = {1867--1888},
  doi     = {10.1364/OE.25.001867}
}

@article{Ficek2002Collective,
  author  = {Z.~Ficek and R.~Tana\'s},
  title   = {Entangled states and collective nonclassical effects in two-atom systems},
  journal = {Phys. Rep.},
  year    = {2002},
  volume  = {372},
  pages   = {369--443},
  doi     = {10.1016/S0370-1573(02)00368-X}
}

@article{Laine2010Witness,
  author  = {E.-M.~Laine and J.~Piilo and H.-P.~Breuer},
  title   = {Witness for initial system-environment correlations in open system dynamics},
  journal = {EPL},
  year    = {2010},
  volume  = {92},
  pages   = {60010},
  doi     = {10.1209/0295-5075/92/60010}
}

@article{Tabesh2020Environment,
	author  = {Tabesh, F. T. and Kamin, F. H. and Salimi, S.},
	title   = {Environment-mediated charging process of quantum batteries},
	journal = {Phys. Rev. A},
	volume  = {102},
	number  = {5},
	pages   = {052223},
	year    = {2020},
	month   = nov,
	doi     = {10.1103/PhysRevA.102.052223}
}

@article{Shelby2001Microwave,
	author  = {Shelby, R. A. and Smith, D. R. and Nemat-Nasser, S. C. and Schultz, S.},
	title   = {Microwave transmission through a two-dimensional, isotropic, left-handed metamaterial},
	journal = {Appl. Phys. Lett.},
	volume  = {78},
	number  = {4},
	pages   = {489--491},
	year    = {2001},
	doi     = {10.1063/1.1343489}
}

@article{Buhmann2007Dispersion,
	author  = {Buhmann, Stefan Yoshi and Welsch, Dirk-Gunnar},
	title   = {Dispersion forces in macroscopic quantum electrodynamics},
	journal = {Prog. Quantum Electron.},
	volume  = {31},
	number  = {2},
	pages   = {51--130},
	year    = {2007},
	doi     = {10.1016/j.pquantelec.2007.03.001}
}

@article{Hadipour2024Cavity,
	author  = {Hadipour, Maryam and Haseli, Soroush and Wang, Dong and Haddadi, Saeed},
	title   = {Proposed Scheme for a Cavity-Based Quantum Battery},
	journal = {Advanced Quantum Technologies},
	volume  = {7},
	pages   = {2400115},
	year    = {2024},
	doi     = {10.1002/qute.202400115}
}

@article{Li2025Bath,
	author  = {Li, Y. and Liu, R. F. and You, J. B. and Yang, W. L. and Guan, H.},
	title   = {Optimal performances of a quantum battery via non-{Markovian} bath modulation},
	journal = {Physical Review E},
	volume  = {112},
	pages   = {064106},
	year    = {2025},
	doi     = {10.1103/4hr3-rl2y}
}

@article{Cong2026Switch,
	author  = {Cong, Zi-Yue and Wei, Zhen-Dong and Yan, Wei-Bin and
	Man, Zhong-Xiao and Xia, Yun-Jie and Zhang, Ying-Jie and Cai, Qing-Yu},
	title   = {Quantum-switch-controlled charging for a quantum battery in a coupled-cavity array},
	journal = {Physical Review A},
	volume  = {114},
	pages   = {033702},
	year    = {2026},
	doi     = {10.1103/rgj8-jmzy}
}

@article{Qiao2026Giant,
	author  = {Qiao, Lei and Zhao, P. Z.},
	title   = {Giant-atom quantum battery},
	journal = {Physical Review A},
	volume  = {114},
	pages   = {022205},
	year    = {2026},
	doi     = {10.1103/w4k2-jytw}
}

@misc{Hadipour2026Spatial,
	author        = {Hadipour, Maryam and Haseli, Soroush},
	title         = {Spatial Phase Control of Energy and Ergotropy in Quantum Batteries},
	howpublished  = {arXiv:2602.18192 [quant-ph]},
	year          = {2026},
	doi           = {10.48550/arXiv.2602.18192},
	url           = {https://arxiv.org/abs/2602.18192}
}

@article{Zhao2026,
	author    = {Zhao, Shun-Cai},
	title     = {Transient-energy-backflow-enhanced ergotropy in an open qubit quantum battery assisted by an auxiliary oscillator},
	journal   = {Phys. Rev. A},
	volume    = {114},
	number    = {2},
	pages     = {023106},
	year      = {2026},
	month     = {Aug},
	publisher = {American Physical Society},
	doi       = {10.1103/8yfq-dcvx}
}

@article{Clark2026,
	author  = {Clark, Rachel N. and Puzio, Bethany and
	Green, Oliver M. and Pradyumna, Siva T. and
	Trojak, Oliver and Politi, Alberto and
	Matthews, Jonathan C. F.},
	title   = {Integrated photonics for continuous-variable quantum optics},
	journal = {Nat. Photonics},
	volume  = {20},
	pages   = {489--503},
	year    = {2026},
	doi     = {10.1038/s41566-026-01864-9}
}

@article{Alexander2025,
	author  = {Alexander, Koen and Benyamini, Avishai and
	Black, Dylan and others},
	title   = {A manufacturable platform for photonic quantum computing},
	journal = {Nature},
	volume  = {641},
	pages   = {876--883},
	year    = {2025},
	doi     = {10.1038/s41586-025-08820-7}
}

@article{Main2025,
	author  = {Main, D. and Drmota, P. and
	Nadlinger, D. P. and others},
	title   = {Distributed quantum computing across an optical network link},
	journal = {Nature},
	volume  = {638},
	pages   = {383--388},
	year    = {2025},
	doi     = {10.1038/s41586-024-08404-x}
}

@article{Lu2025,
	author  = {Lu, Zhi-Guang and Tian, Guoqing and
	Lü, Xin-You and Shang, Cheng},
	title   = {Topological Quantum Batteries},
	journal = {Phys. Rev. Lett.},
	volume  = {134},
	pages   = {180401},
	year    = {2025},
	doi     = {10.1103/PhysRevLett.134.180401}
}

@article{Buscemi2025,
	author  = {Buscemi, F. and Gangwar, R. and Goswami, K.
	and Badhani, H. and Pandit, T. and Mohan, B.
	and Das, S. and Bera, M. N.},
	title   = {Causal and Noncausal Revivals of Information:
	A New Regime of {Non-Markovianity} in
	Quantum Stochastic Processes},
	journal = {PRX Quantum},
	volume  = {6},
	pages   = {020316},
	year    = {2025},
	doi     = {10.1103/PRXQuantum.6.020316}
}

@article{Gangwar2025,
	author  = {Gangwar, R. and Pandit, T. and Goswami, K.
	and Das, S. and Bera, M. N.},
	title   = {Squashed quantum {non-Markovianity}:
	A measure of genuine quantum
	{non-Markovianity} in states},
	journal = {Quantum},
	volume  = {9},
	pages   = {1646},
	year    = {2025},
	doi     = {10.22331/q-2025-02-26-1646}
}

@misc{Murphy2026,
	title={Energetic channels in finite many-body quantum charging}, 
	author={Dara Murphy and George Mihailescu and Anne Matthies and Irene D'Amico and Steve Campbell},
	year={2026},
	eprint={2610.22034},
	archivePrefix={arXiv},
	primaryClass={quant-ph},
	url={https://arxiv.org/abs/2610.22034}, 
}

@article{Murphy2025,
	author  = {Murphy, Dara and Kiely, Anthony and
	D'Amico, Irene and Campbell, Steve},
	title   = {Ergotropy transport in a one-dimensional
	spin chain},
	journal = {Phys. Rev. A},
	volume  = {112},
	number  = {5},
	pages   = {052214},
	year    = {2025},
	doi     = {10.1103/96cm-ktcb}
}
	
\end{document}